\documentclass[12pt,a4paper]{article}
\usepackage{amsmath,amsthm,amssymb}
\usepackage{graphicx}
\usepackage{float}
\usepackage{array}
\usepackage{booktabs}
\usepackage{subfigure}
\usepackage[hyperindex,breaklinks]{hyperref}
\usepackage{xcolor}
\usepackage{enumitem}

\newtheorem{assumption}{Assumption}

\newtheorem{theorem}{Theorem}[section]
\newtheorem{lemma}[theorem]{Lemma}
\newtheorem{corollary}[theorem]{Corollary}

\newtheorem{proposition}[theorem]{Proposition}
\newtheorem{definition}[theorem]{Definition}
\newtheorem{example}[theorem]{Example}

\newtheorem{remark}[theorem]{Remark}
\numberwithin{equation}{section}

\allowdisplaybreaks[4]
\hypersetup{colorlinks=true,linkcolor=blue, anchorcolor=green, citecolor=cyan, urlcolor=red, filecolor=magenta, pdftoolbar=true}

\usepackage{cleveref}

\crefformat{section}{#2#1#3}
\Crefformat{section}{#2#1#3}
\crefformat{subsection}{#2#1#3}
\Crefformat{subsection}{#2#1#3}
\crefformat{subsubsection}{#2#1#3}
\Crefformat{subsubsection}{#2#1#3}

\crefname{section}{sec.}{secs.}
\Crefname{section}{Sec.}{Secs.}
\crefname{subsection}{subsec.}{subsecs.}
\Crefname{subsection}{Subsec.}{Subsecs.}
\crefname{subsubsection}{subsubsec.}{subsubsecs.}
\Crefname{subsubsection}{Subsubsec.}{Subsubsecs.}

\makeatletter
\renewcommand{\p@subsection}{}
\renewcommand{\p@subsubsection}{}
\makeatother

\usepackage{titlesec} 

\titleformat{\section}
    {\centering\large\bfseries} 
    {\thesection} 
    {1em} 
    {} 
    [\vspace{0.5ex}] 

\titleformat{\subsection}
    {\centering\normalsize\bfseries}  
    {\thesubsection}
    {1em}
    {}
    [\vspace{0.3ex}]

    \titleformat{\subsubsection}
    {\centering\normalsize\bfseries}  
    {\thesubsubsection}
    {1em}
    {}
    [\vspace{0.1ex}]

\titlespacing*{\section}{0pt}{3ex}{2ex} 
\titlespacing*{\subsection}{0pt}{2.5ex}{1.5ex}

\renewcommand{\thesection}{\arabic{section}}           
\renewcommand{\thesubsection}{\thesection.\arabic{subsection}} 
\renewcommand{\thesubsubsection}{\thesubsection.\arabic{subsubsection}} 

\titlespacing*{\section}{0pt}{3ex}{2ex} 
\titlespacing*{\subsection}{0pt}{2.5ex}{1.5ex}

\renewcommand{\thesection}{\arabic{section}}           
\renewcommand{\thesubsection}{\thesection.\arabic{subsection}} 
\renewcommand{\thesubsubsection}{\thesubsection.\arabic{subsubsection}} 

\titlespacing*{\section}{0pt}{12pt}{6pt} 

\makeatletter
\renewcommand{\@maketitle}{%
  \newpage
  \null
  \vskip 2em
  \begin{center}
    {\Large\bfseries \@title \par}
    \vskip 1.5em
    {\normalsize \@author}
  \end{center}
  \par
  \vskip 1.5em
}
\makeatother

\definecolor{blue}{RGB}{0, 0, 255}

\newcommand{\yaqi}[1]{\textcolor{black}{#1}}

\usepackage{chngcntr}
\counterwithout{equation}{section}

\usepackage[T1]{fontenc}
\usepackage[utf8]{inputenc}
\usepackage{lmodern}
\usepackage[margin=1in]{geometry}
\usepackage{mathtools}
\usepackage{microtype}
\hypersetup{
    colorlinks=true,
    linkcolor=blue!45!black,
    citecolor=blue!45!black,
    urlcolor=blue!45!black
}

\newcommand{\EN}{E_{\rm SC}^{(N)}}
\newcommand{\Einf}{E_{\rm SC}^{(\infty)}}
\newcommand{\CN}{C_{\mathrm{SC}}^{(N)}}
\newcommand{\Cinf}{C_{\mathrm{SC}}^{(\infty)}}
\newcommand{\XN}{\chi_{\mathrm{SC}}^{(N)}}
\newcommand{\Xinf}{\chi_{\mathrm{SC}}^{(\infty)}}
\DeclareMathOperator{\Lip}{Lip}
\DeclareMathOperator{\Fix}{Fix}

\newcommand{\R}{\mathbb{R}}
\newcommand{\eps}{\varepsilon}

\setlist[enumerate]{itemsep=3pt,topsep=5pt}
\hypersetup{
  pdftitle={Finite-Size Scaling Laws for Entanglement Percolation in Series-Parallel Quantum Networks},
  pdfsubject={Exact convergence rates, critical behaviors, and series-parallel recursions}
}
\begin{document}
\title{A Note on Scaling Laws for Entanglement Percolation
in Series-Parallel Quantum Networks: Exact
Convergence Rates and Critical Behavior}








\author{
Kan He$^{1,2}$ \thanks{The authors are listed in alphabetical order by surname. } \thanks{\texttt{hekanquantum@163.com}},
Jinchuan Hou$^{2}$\thanks{\texttt{jinchuanhou@aliyun.com}},
Jun Shu$^{3}$\thanks{\texttt{junshu@mail.xjtu.edu.cn}},
 Yaqi Zhao$^{4}$ \thanks{\texttt{zhaoyaqi@xaut.edu.cn}}
\\[8pt]
{\small
$^1$School of Mathematics and Statistics, Shaanxi Normal University, Xi'an, 710119, China
\\
$^2$College of Mathematics, Taiyuan University of Technology, Taiyuan, 030024, China
\\
$^3$School of Mathematics and Statistics and Ministry of Education Key Lab of Intelligent Networks and Network Security, Xi'an Jiaotong University, Xi'an 710049, China
\\
$^4$School of Mathematics, Xi'an University of Technology, Xi'an, 710054, China
}
}

\date{}

\date{}

\maketitle

\begin{abstract}

This paper complements the operator-theoretic model of entanglement percolation in series-parallel quantum networks proposed in [He K, Hou J, Zhao Y. arXiv:2609.26367] by developing its finite-size scaling theory.
The end-to-end entanglement is represented through the accumulated logarithmic loss of the effective links, which yields a necessary and sufficient criterion for a nonzero limiting entanglement and an exact formula for the finite-size error. For parallel-then-series networks, local defects of order $n^{-p}$ produce stretched-exponential decay for $0<p<1$, algebraic decay at $p=1$, and algebraic convergence to a positive limit for $p>1$. For the continuous-variable concentration rule of negativity percolation, linearly increasing widths give exponential convergence, whereas logarithmic widths exhibit a sharp positivity threshold with algebraic rate. For the discrete-variable concurrence
rule, fixed width at least two gives a quadratic vanishing of the attenuation rate, \yaqi{the critical scaling regime of order} $N^{-1/2}$, and
an explicit scaling function. We then extend the analysis to arbitrary finite series-parallel reduction trees, with exact logarithmic recursions, interval certificates, and propagation of local approximation errors. For fixed homogeneous motifs, terminal bridges determine whether the repeated-module \yaqi{critical region} has exponent one or one half; weak-source critical widths depend on the shortest-path length and multiplicity. Hierarchical substitution converts iteration rates into scaling laws in the total number of elementary resources.
\end{abstract}


\section{Introduction}

Building large-scale quantum networks is an important direction in the development of quantum communication \cite{Quantum_network1997, Qinter,Network_2023}. One of the main approaches is to use quantum repeaters to achieve entanglement distribution among distant users, because of the constraints imposed by {current devices and technologies}~\cite{repeater1, pan4600}.
This raises a fundamental question: to what extent must entanglement be established between two adjacent relay nodes for entanglement sharing to be achieved between two distant nodes?

Due to limitations in research methods and tools, theoretical studies of entanglement distribution in quantum networks were for a considerable period confined to network scenarios of finite scale and with specific structures (\cite{Quantum_network1997, Percolation2008}). \yaqi{It follows that}, with the continuous growth in the number of quantum communication users and the communication demands among multiple users, the scale of quantum networks will expand rapidly. To study entanglement distribution in large-scale quantum networks, it is theoretically necessary to \yaqi{analyze} network models in the thermodynamic limit. Percolation, a theory derived from {statistical physics}, offers a feasible approach to addressing this problem \cite{Broadbent_Hammersley_1957, Percolation_Shklovskii1984}. It propelled research in statistical physics regarding system connectivity and critical phenomena, investigated connectivity and robustness in communication and transportation networks.

In 2007, this theory is utilized to analyze the process of entanglement distribution between two long-distance parties through repeaters~\cite{Percolation_CEP2007}, for which, the concept of the classical entanglement percolation and the quantum entanglement percolation were first introduced which  demonstrates that quantum entanglement swapping protocol~\cite{Enetanglement_swapping_1999, MAMA1993} can reduce the threshold of the entanglement in specific regular lattice, thereby improving the robustness of entanglement distribution in this QN. This distinctive phenomenon highlights the quantum advantage over classical bond percolation~\cite{Classical_percolation1980}. \yaqi{In recent yearst} the entanglement percolation has become a \yaqi{significant framework} that lies at the intersection of quantum information theory~\cite{Nielsen2010}, statistical mechanics~\cite{Statistical_mechanics1956}, and network science~\cite{Statistical_ComplexNet2002,Complex_net_percolation2010}. It examines the propagation and distribution of quantum entanglement across complex networks~\cite{Complex_network2006,Complex_net_2011}, drawing parallels with classical percolation theory~\cite{Classical_percolation1980,Classical_percolation1980_2,Classical_percolation1982,Classical_percolation1994,Classical_percolation1999,Classical_percolation2015}, which studies the connectivity of networks under random occupation of their links or nodes. Since then, the research {on} entanglement percolation is generalized to mixed-state QNs~\cite{Percolation_mixed2010,Percolation_noisy}, multipartite-state QNs~\cite{Percolation_multi2010} and complex network models~\cite{Percolation2009,Percolation_complex2009,Percolation_cluster2011,Percolation_LargeScale2022,path-percolation_UVflower2024,NathGCP2026}. Entanglement percolation theory has made great progress; see~\cite{Percolation_review2021,MengReview2023} for recent surveys. However, the network percolation protocols in these studies remained probabilistic. A \yaqi{analytically tractable} deterministic entanglement transmission (DET) scheme~\cite{DET2023} was found to correspond to a new
variant of percolation, known as concurrence percolation theory (ConPT)~\cite{Percolation_ConPT2021,Percolation_LargeScale2022}.
In the DET scheme, each local operation and classical communication (LOCC) step succeeds deterministically (with a probability of one), thus eliminating interference from classical randomness and {in contrast to} its probabilistic predecessors~\cite{Percolation_CEP2007}; studying the corresponding ConPT subsequently reveals that large-scale DET fundamentally differs from network percolation under classical noise~\cite{netw-percolation_ceah00, Percolation_QMemo2024, path-percolation_mhrk24}.

The theory of entanglement percolation uses statistical and numerical methods to investigate the \yaqi{mechanisms for achieving} entanglement distribution within quantum networks. However, existing studies still rely substantially on numerical simulations and approximation methods, which limits the analytical characterization of the underlying mechanisms and the asymptotic behavior of large-scale entanglement percolation. These limitations are not necessarily intrinsic to percolation problems. Recently, some \yaqi{significant contributions} have been obtained that explore mathematical  explanations for the emergent phenomena of complex large models (\cite{math-model-bigmodel1, math-model-bigmodel2, Operator_model_emergent}). Specially in ~\cite{Operator_model_emergent}, Shu, Jia, Meng and Xu have developed operator-theoretic approaches to provide mathematical descriptions of emergent behavior and scaling properties in other complex systems. In particular, a limit-theoretic framework for foundation models describes a large-scale system through the composition of basic operators and characterizes its asymptotic behavior through the limit of the resulting operator sequence. This perspective suggests that the emergence of macroscopic behavior in a large-scale system can, in suitable settings, be studied through the composition and limiting behavior of its underlying operators. Inspired by aforementioned research, He, Hou and Zhao established an operator limit model for entanglement percolation in quantum networks \cite{HeHouZhao}. Within this framework, the elementary operations involved in entanglement percolation are represented by superoperators, and the overall percolation process is formulated through their composition. This enables us to analytically characterize the ordering of percolation operations, the existence of percolation thresholds, and the associated saturation behavior.

However, a quantitative question remains: at what rate does the finite-network entanglement approach its limiting value, and how should local resources scale to control that rate? This paper answers this question for the operator-theoretic model of~\cite{HeHouZhao}. The analysis has three components.
First, we express extinction rates and positive-limit convergence rates through the accumulated logarithmic loss of the effective links; this yields an exact finite-size error formula and a three-regime classification for power-law defects. Second, we apply the framework to the continuous-variable (CV) and discrete-variable (DV) concentration rules introduced in~\cite{NegPT,Ratio_negativity2024} and~\cite{DET2023,Percolation_ConPT2021}, respectively, and derive width-scheduling thresholds and explicit critical \yaqi{regions}. Third, we extend the analysis to arbitrary finite series--parallel reduction trees, with certified error propagation, a terminal-bridge classification, and hierarchical resource scaling. The term \emph{scaling law}
is used here in the sense of the convergence rate of $E_{\rm SC}^{(N)}$ to $E_{\rm SC}^{(\infty)}$; it is not the transport-capacity scaling of~\cite{KimPopovski2026}.

This paper is a companion to~\cite{HeHouZhao}, where we establishes the
operator-theoretic model, the series and parallel composition rules, the
order-independence criteria, and the existence of a positive percolation
threshold for power-law defects. The present paper keeps that model fixed and
develops its finite-size scaling theory. 

\yaqi{The remainder of the paper is organized as follows.
Section~\ref{sec:parallel-series} develops the accumulated-loss representation and power-law classification for parallel-then-series networks, and applies this framework to CV width schedules. Section~\ref{sec:dv} studies the saturation threshold, critical \yaqi{region}, and width requirements for DV networks.
Section~\ref{sec:calculus} extends the analysis to arbitrary finite series--parallel reduction trees, including error bounds, module sequences, fixed motifs, and hierarchical networks. The final section summarizes the main conclusions and clarifies their scope and limitations.}

\section{Parallel-then-series networks}\label{sec:parallel-series}

In \cite{HeHouZhao}, an entanglement percolation processing in quantum networks is a limiting process of superoperator composition, i.e., assume that $\rho_{\rm net}$ is the initial state of a quantum network, $S, T$ are the two long-distance nodes, $\rho_{\rm ST}$ denotes the final state between $S,T$ by acting quantum operations $\Lambda_i$ (superoperators)~\cite{Kraus1983} on $\rho_{\rm net}$ such that 
$\rho_{\rm ST}^{(M)}=\Lambda_M \circ \Lambda_{M-1} \circ ... \Lambda_1 (\rho_{\rm net}).$
Then the performance function is defined as $$E^{(M)}_{\rm SC}=E(\rho_{\rm ST}^{(M)}),$$
where $E$ is a bipartite entanglement measure~\cite{Axiomatic_def_measure2009,measure2007,EM2000} taking values in $[0,1]$. 

In this work, we study the asymptotic behavior of effective scalar maps induced by a specific entanglement-distribution protocol. More specifically, we determine, via quantum operations, the fundamental series and parallel composition rules for a chosen entanglement measure. The resulting network output is then described by the composition or iteration of scalar maps on the interval $[0,1]$. Thus, the notion of an operator limit is realized at the level of these induced effective maps. We do not assume that the underlying quantum superoperators $\mathcal{A}_M=\Lambda_M \circ \Lambda_{M-1} \circ ... \Lambda_1$ converge in the operator topology as $M\to \infty$.

\begin{figure}
    \centering
    \subfigure[]{
    \includegraphics[width=150pt]{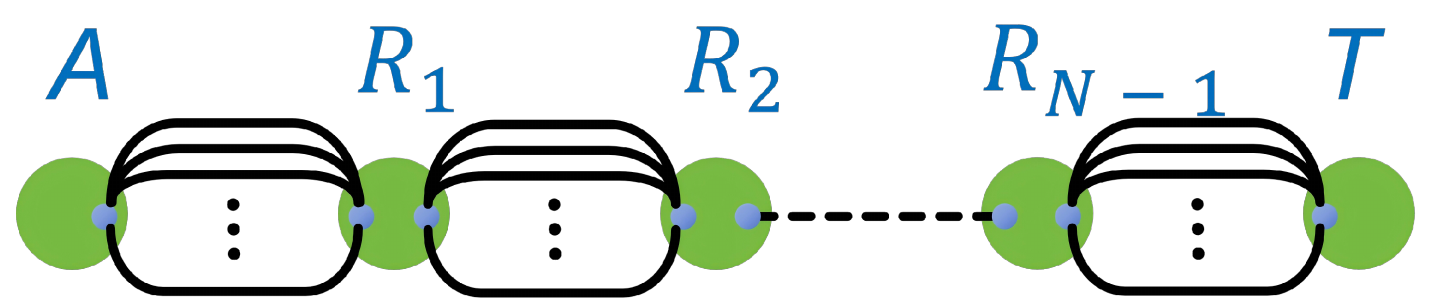}
    \label{fig_pst1}
    }
    \subfigure[]{
    \includegraphics[width=150pt]{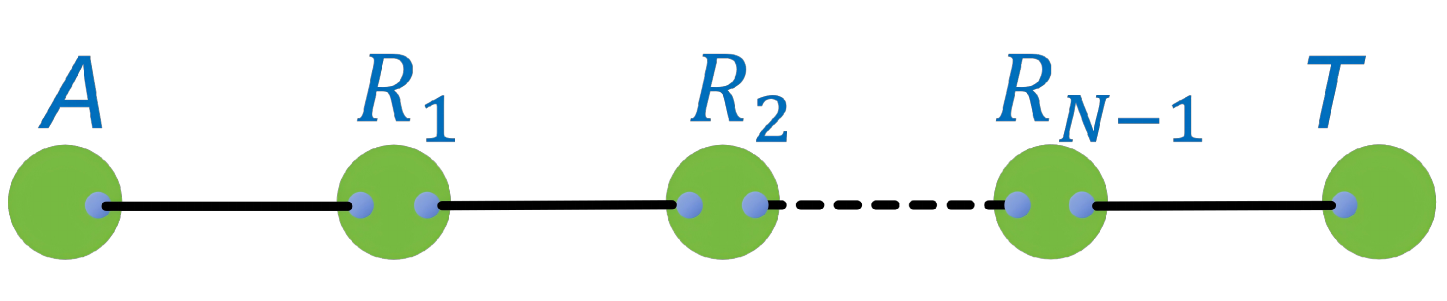}
    \label{fig_series}
    }
    \caption{Parallel-then-series network.~A parallel-then-series network~\subref{fig_pst1}~and its~\subref{fig_series}~reduction type.}
    \label{fig_pst}
\end{figure}

We consider a family of parallel-then-series networks with $N$ ($N\geq2$) parallel segments as shown in Fig.~\ref{fig_pst1}, each can be reduced to a chain of $N$ effective
two-terminal segments in the form of series network shown in Fig.~\ref{fig_series}. Let $e_n$ be the normalized entanglement of the
$n$th effective segment. In a purely series network, $e_n$ is the
entanglement of a source state. In a parallel-then-series network, $e_n$
is the entanglement after concentration within the $n$th parallel block.

\begin{assumption}{\bf [Multiplicative series rule]}
\label{ass:product}
There is a fixed sequence $(e_n)_{n\ge1}$ such that $0<e_n\le1$ and
\begin{equation}
  E_{\rm SC}^{(M)}=\prod_{n=1}^{N}e_n,\qquad N\ge1.
  \label{eq:product}
\end{equation}
Note that in purely series networks, $M=N$; in a parallel-then series network, $M=N+N_c$, here $N_c$ denotes the number of parallel operations. Increasing $N$ means taking longer initial segments of this same sequence.
The local protocols and the entanglement measure are chosen so that
\eqref{eq:product} holds for the output under consideration.
\end{assumption}

Throughout the analysis of parallel-then-series
networks, $N$ denotes the number of effective series
segments. We write $\EN:=\prod_{n=1}^{N}e_n$.
The number of elementary operations and the total
resource count are treated separately. In particular,
the asymptotic parameter $N$ need not coincide with
the number of quantum operations.
This assumption is realized by the series rules for the DV concurrence
and CV ratio negativity considered in~\cite{HeHouZhao}. We make no
claim that every entanglement measure or every series-parallel protocol
satisfies it. If some $e_n=0$, the output is zero from that index onward;
this finite-step extinction case is excluded only to permit logarithms.
Since the sequence $\{E_{\rm SC}^{(N)}\}_N$ is decreasing and bounded, it converges, and its limit is denoted by  $\Einf$.

\begin{definition}[Percolation and scaling error]
Under Assumption~\ref{ass:product}, we say that the family exhibits
long-range entanglement percolation if $\Einf>0$, and saturated
percolation if $\Einf=1$. Its finite-size error is
\begin{equation}
  \Delta_N=\lvert\EN-\Einf\rvert=\EN-\Einf.
  \label{eq:delta}
\end{equation}
A scaling law is a quantitative asymptotic description or bound for
$\Delta_N$ as $N\to\infty$, with its assumptions stated explicitly.
\end{definition}

We write $u_N\sim v_N$ if $u_N/v_N\to1$,
and $u_N\asymp v_N$ if their ratio is bounded above and below by
positive constants independent of $N$ for all sufficiently large $N$.

\subsection{An exact representation of the scaling error}
\label{sec:master}

Define the local defect and the logarithmic loss by
\begin{equation}
  d_n=1-e_n,\qquad a_n=-\ln e_n.
  \label{eq:loss-definitions}
\end{equation}
Let 
\begin{equation}
    \qquad
  S_N=\sum_{n=1}^{N}a_n.
\end{equation}

\begin{theorem}[Accumulated losses and tail losses]
\label{thm:master}
Under Assumption~\ref{ass:product}, the following statements hold.
\begin{enumerate}[label=\textup{(\roman*)}]
\item For every $N$,
\begin{equation}
  \EN=\exp(-S_N).
  \label{eq:exact-exp}
\end{equation}
Moreover,
\begin{equation}
  \Einf>0
  \quad\Longleftrightarrow\quad
  \sum_{n=1}^{\infty}a_n<\infty
  \quad\Longleftrightarrow\quad
  \sum_{n=1}^{\infty}d_n<\infty.
  \label{eq:criterion}
\end{equation}
\item If $\sum_n a_n=\infty$, then $\Einf=0$ and
\begin{equation}
  \Delta_N=\exp(-S_N).
  \label{eq:extinction-error}
\end{equation}
\item If $\sum_n a_n<\infty$, define
\begin{equation}
  R_N=\sum_{n>N}a_n,\qquad D_N=\sum_{n>N}d_n.
  \label{eq:tails}
\end{equation}
Then
\begin{equation}
  \Delta_N=\Einf\bigl(e^{R_N}-1\bigr),
  \label{eq:exact-tail-error}
\end{equation}
and the finite-size bounds
\begin{equation}
  \Einf D_N\le\Delta_N\le\EN D_N\le D_N
  \label{eq:finite-tail-bounds}
\end{equation}
hold. If infinitely many $e_n$ are strictly less than one, then
\begin{equation}
  \Delta_N\sim\Einf R_N\sim\Einf D_N.
  \label{eq:tail-equivalence}
\end{equation}
If $e_n=1$ eventually, then $\Delta_N=0$ eventually.
\end{enumerate}
\end{theorem}

\begin{proof}
By the classical theory of infinite products~\cite{Knopp1990}, taking
logarithms of \eqref{eq:product} proves \eqref{eq:exact-exp}.
Since $a_n\ge0$, the product has a positive limit if and only if
$\sum_n a_n$ is finite. For $0<x\le1$,
\begin{equation}
  1-x\le-\ln x\le\frac{1-x}{x}.
  \label{eq:log-comparison}
\end{equation}
Thus summability of $(a_n)$ implies summability of $(d_n)$. Conversely,
if $\sum_n d_n<\infty$, then $e_n\to1$, so $e_n\ge1/2$ eventually.
Equation~\eqref{eq:log-comparison} then gives $a_n\le2d_n$ eventually.
The finite initial terms cause no problem because every $e_n>0$.
This proves \eqref{eq:criterion}. The divergent case immediately gives
\eqref{eq:extinction-error}.

In the convergent case, $S_\infty=S_N+R_N$, hence
\[
  \EN=e^{-S_\infty}e^{R_N}=\Einf e^{R_N},
\]
which proves \eqref{eq:exact-tail-error}. The lower bound in
\eqref{eq:finite-tail-bounds} follows from $e^u-1\ge u$ and $R_N\ge D_N$.
For the upper bound, the elementary inequality
\[
  1-\prod_{n=N+1}^{m}(1-d_n)\le\sum_{n=N+1}^{m}d_n
\]
and passage to $m\to\infty$ give
\[
  \Delta_N=\EN\left(1-\prod_{n>N}e_n\right)\le\EN D_N.
\]
Since $\EN\le1$, the remaining inequality follows.

Finally, $R_N\to0$ implies $e^{R_N}-1\sim R_N$. For every $\eta>0$,
the relation $-\ln(1-d)/d\to1$ as $d\downarrow0$ gives, for all
sufficiently large $n$,
\[
  d_n\le a_n\le(1+\eta)d_n.
\]
This remains valid when $d_n=0$. Summing over a tail proves $R_N/D_N\to1$
whenever the tails are nonzero. The eventual-zero case is immediate.
\end{proof}

\yaqi{This theorem converts the product of effective link parameters into a sum of logarithmic losses. It distinguishes two mechanisms: a divergent accumulated loss forces the end-to-end entanglement to vanish, whereas a finite total loss gives a positive limit, with the remaining tail loss determining the finite-size error.}

\begin{remark} Here we note that there is no universal length exponent.
\label{rem:no-universal}
For any nonincreasing sequence $u_N\in(0,1]$, set $u_0=1$ and
$e_n=u_n/u_{n-1}$. Then $0<e_n\le1$ and $\EN=u_N$. Therefore the
product rule and existence of a limit alone do not prescribe a rate.
Additional information about the local losses is indispensable.
In particular, the pointwise inequalities $e_n<1$ do not imply
uniform exponential decay or even extinction.
\end{remark}

\begin{remark}
Theorem~\ref{thm:master} is based on classical
properties of infinite products. Its role here is
to provide a common quantitative framework for
entanglement attenuation and finite-size errors.
For general series-parallel networks, the elementary
edge values cannot in general be multiplied directly.
Instead, one must first evaluate the effective
output of each subnetwork using the prescribed
reduction protocol. The resulting module losses,
rather than the individual edge losses, determine
the asymptotic behavior of serial compositions.
\end{remark}

\subsection{Exponential and algebraic scaling regimes}
\label{sec:classification}

\begin{proposition}[Exponential attenuation]
\label{prop:exponential}
Under Assumption~\ref{ass:product}:
\begin{enumerate}[label=\textup{(\roman*)}]
\item If $e_n=a\in(0,1)$ for all $n$, then
\begin{equation}
  \EN=a^N=\exp(-N/\xi),\qquad
  \xi=\frac1{-\ln a}.
  \label{eq:uniform-exp}
\end{equation}
\item If $e_n\le q<1$ for all sufficiently large $n$, then
$\Einf=0$ and $\Delta_N=O(q^N)$.
\item If $S_N/N\to\mu\in(0,\infty)$, then
\begin{equation}
  \EN=\exp[-\mu N+o(N)].
  \label{eq:mean-loss-exp}
\end{equation}
In particular, if $e_n\to \yaqi{a}\in(0,1)$, then $\mu=-\ln \yaqi{a}$.
\end{enumerate}
\end{proposition}

\begin{proof}
The first statement is the product of identical factors. For the second,
if the bound starts at $n_0$, then
\[
  \EN\le\left(\prod_{n<n_0}e_n\right)q^{N-n_0+1}.
\]
The third follows from \eqref{eq:exact-exp}; its last assertion is
Ces\`aro convergence applied to $a_n\to-\ln \yaqi{a}$.
\end{proof}

\begin{remark}
Equation~\eqref{eq:mean-loss-exp} is a logarithmic asymptotic statement.
It does not, without an additional assumption, imply
$\EN\sim C e^{-\mu N}$ for a fixed positive constant $C$.
\end{remark}

\begin{theorem}[Power-law classification]
\label{thm:power}
Suppose Assumption~\ref{ass:product} holds and
\begin{equation}
  d_n=1-e_n\sim a n^{-p},\qquad a>0,\quad p>0.
  \label{eq:power-defect}
\end{equation}
Then:
\begin{enumerate}[label=\textup{(\roman*)}]
\item If $0<p<1$, then $\Einf=0$ and
\begin{equation}
  \EN=\exp\left[-\frac{a}{1-p}N^{1-p}(1+o(1))\right].
  \label{eq:stretched-exp}
\end{equation}
\item If $p=1$, then $\Einf=0$ and
\begin{equation}
  \EN=N^{-a+o(1)}.
  \label{eq:critical-power}
\end{equation}
If, more strongly, for some $\eta>0$,
\begin{equation}
  d_n=\frac an+O(n^{-1-\eta}),
  \label{eq:strong-critical}
\end{equation}
then there is a constant $C\in(0,\infty)$ such that
\begin{equation}
  \EN\sim C N^{-a}.
  \label{eq:exact-critical-power}
\end{equation}
\item If $p>1$, then $\Einf>0$ and
\begin{equation}
  \Delta_N\sim\frac{a\Einf}{p-1}N^{-(p-1)}.
  \label{eq:positive-power}
\end{equation}
\end{enumerate}
\end{theorem}

\begin{proof}
Since $d_n\to0$, $a_n=-\ln(1-d_n)\sim d_n\sim an^{-p}$.
For $0<p<1$, comparison with the integral of $x^{-p}$ gives
\[
  S_N\sim\frac{a}{1-p}N^{1-p}.
\]
For $p=1$, the same comparison gives
$S_N=a\ln N+o(\ln N)$. Substitution into \eqref{eq:exact-exp}
proves \eqref{eq:stretched-exp} and \eqref{eq:critical-power}.

Under \eqref{eq:strong-critical}, Taylor expansion yields
\[
  a_n-\frac an=O(n^{-1-\eta})+O(n^{-2}),
\]
which is summable. Since
$\sum_{n=1}^{N}n^{-1}=\ln N+\gamma_{\mathrm E}+o(1)$, there is
$B\in\R$ such that $S_N=a\ln N+B+o(1)$. Thus
$\EN\sim e^{-B}N^{-a}$.

If $p>1$, Theorem~\ref{thm:master} gives a positive limiting product.
Integral comparison for the tail gives
\[
  R_N\sim a\sum_{n>N}n^{-p}
  \sim\frac{a}{p-1}N^{1-p}.
\]
Equation~\eqref{eq:tail-equivalence} proves \eqref{eq:positive-power}.
\end{proof}

\yaqi{The exponent $p$ determines how rapidly the local defect decreases
with the module index $n$ as shown in Table~\ref{tab:power-law-regimes}. The resulting global behavior is governed
by whether the accumulated defect is summable. For $0<p<1$, the
cumulative loss diverges at order $N^{1-p}$, causing stretched-exponential
decay. At $p=1$, the cumulative loss grows logarithmically, leading to
algebraic decay. For $p>1$, the total loss is finite, so the limiting
entanglement is positive and the finite-size error is controlled by
the tail loss. Thus, $p=1$ separates vanishing from positive limiting
entanglement in this product model. Here, $n$ indexes the modules or
stages; its interpretation as physical distance depends on the network
architecture. In an implementation, $d_n$ may represent the effective loss of the
$n$th module, so the exponent $p$ quantifies how quickly successive
modules approach the ideal rule within the chosen network model.}

\begin{table}[H]
\centering
\footnotesize
\caption{Asymptotic regimes for power-law local defects
$d_n\sim a n^{-p}$.}
\label{tab:power-law-regimes}
\begin{tabular}{ccll}
\toprule
Regime & Accumulated loss & Limiting entanglement
& Finite-size behavior \\
\midrule
$0<p<1$
& Divergent, of order $N^{1-p}$
& $\Einf=0$
& Stretched-exponential decay \\
$p=1$
& Divergent, of order $\ln N$
& $\Einf=0$
& Algebraic decay, $\EN=N^{-a+o(1)}$ \\
$p>1$
& Finite
& $\Einf>0$
& $\Delta_N\sim
\frac{a\Einf}{p-1}N^{-(p-1)}$ \\
\bottomrule
\end{tabular}
\end{table}

\begin{remark}
When $0<p<1$, \eqref{eq:stretched-exp} does not in general mean
$\EN\sim\exp[-aN^{1-p}/(1-p)]$; lower-order terms in the logarithm
can still be unbounded. Likewise, $d_n\sim a/n$ alone permits
logarithmic corrections to $N^{-a}$. For example, if eventually
$d_n=a/n+b/(n\ln n)$, with the finite initial terms chosen in $[0,1)$,
then expansion of $-\ln(1-d_n)$ gives
$\EN\sim C N^{-a}(\ln N)^{-b}$ for some $C>0$.
\end{remark}

\begin{corollary}[A rate from a one-sided resource condition]
\label{cor:one-sided}
If Assumption~\ref{ass:product} holds and, for some $p>1$,
\begin{equation}
  e_n\ge1-(n+1)^{-p}\qquad(n\ge1),
  \label{eq:one-sided-condition}
\end{equation}
then $\Einf>0$ and, for every $N\ge1$,
\begin{equation}
  0\le\Delta_N\le\frac{(N+1)^{1-p}}{p-1}.
  \label{eq:one-sided-rate}
\end{equation}
\end{corollary}

\begin{proof}
The defects are bounded by a summable sequence, so the limiting product
is positive. Equation~\eqref{eq:finite-tail-bounds} and monotonicity of
$x^{-p}$ give
\[
  \Delta_N\le D_N\le\sum_{n>N}(n+1)^{-p}
  \le\int_{N+1}^{\infty}x^{-p}\,dx
  =\frac{(N+1)^{1-p}}{p-1}.
\]
\end{proof}

The hypothesis of Corollary~\ref{cor:one-sided} is the type of
percolation condition used in~\cite{HeHouZhao}. The corollary provides
a quantitative rate without strengthening that one-sided condition.
It gives an upper bound, not a matching lower bound: the actual defects
may be much smaller than $(n+1)^{-p}$.

\begin{example}
For $e_n=1-(n+1)^{-1}=n/(n+1)$, telescoping gives
\begin{equation}
  \EN=\frac1{N+1}.
  \label{eq:benchmark-one}
\end{equation}
For $e_n=1-(n+1)^{-2}=n(n+2)/(n+1)^2$, one obtains
\begin{equation}
  \EN=\frac{N+2}{2(N+1)},\qquad
  \Einf=\frac12,\qquad
  \Delta_N=\frac1{2(N+1)}.
  \label{eq:benchmark-two}
\end{equation}
The second example displays algebraic convergence to a positive limit,
as distinct from algebraic decay to zero.
\end{example}

\subsection{Continuous-variable networks: width and convergence rates}
\label{sec:cv}

Consider the CV composition rule for two-mode squeezed vacuum
source states~\cite{P2002} introduced in~\cite{NegPT,Ratio_negativity2024} and restated
in~\cite{HeHouZhao}. This is the parallel rule of negativity percolation; it is
used here as a specified scalar model, not as a universal law. Suppose every
source state has ratio negativity $\chi_0\in(0,1)$ and the $n$th parallel block
has integer width $K_n\ge1$. The specified concentration rule gives
\begin{equation}
  e_n=\chi_n
  =\frac{\chi_0}{\sqrt{\chi_0^2+(1-\chi_0^2)^{K_n}}}
  =\left(1+\frac{r^{K_n}}{\chi_0^2}\right)^{-1/2},
  \qquad r=1-\chi_0^2\in(0,1).
  \label{eq:cv-rule}
\end{equation}
After series composition,
\begin{equation}
  \XN=\prod_{n=1}^{N}\chi_n,\qquad
  a_n=\frac12\ln\left(1+\frac{r^{K_n}}{\chi_0^2}\right).
  \label{eq:cv-loss}
\end{equation}
The results in this section are conditional on
\eqref{eq:cv-rule}--\eqref{eq:cv-loss}.

If $K_n=K$ for every $n$, then
\begin{equation}
  \XN=\left(1+\frac{r^K}{\chi_0^2}\right)^{-N/2},
  \qquad \Xinf=0.
  \label{eq:cv-fixed-width}
\end{equation}
Thus every finite, fixed width gives exponential attenuation in this
model. Its attenuation length is
\begin{equation}
  \xi_K=\frac{2}{\ln(1+r^K/\chi_0^2)}
  \sim2\chi_0^2 r^{-K}\qquad(K\to\infty).
  \label{eq:cv-width-length}
\end{equation}

\begin{theorem}[Linear width and exponential convergence]
\label{thm:cv-linear}
Under \eqref{eq:cv-rule}, let $K_n=n$. Then $\Xinf>0$ and
\begin{equation}
  \XN-\Xinf
  \sim\frac{\Xinf}{2\chi_0^4}r^{N+1}.
  \label{eq:cv-linear-rate}
\end{equation}
\end{theorem}

\begin{proof}
Equation~\eqref{eq:cv-loss} gives
$a_n\sim r^n/(2\chi_0^2)$, so $\sum_n a_n<\infty$. Furthermore,
\[
  R_N\sim\frac1{2\chi_0^2}\sum_{n>N}r^n
  =\frac{r^{N+1}}{2\chi_0^2(1-r)}
  =\frac{r^{N+1}}{2\chi_0^4}.
\]
Theorem~\ref{thm:master} proves the claimed asymptotic equivalence.
\end{proof}

\begin{example}[A controlled numerical value]
\label{ex:cv-numerical}
For $K_n=n$, define the partial product
\[
  P_m=\prod_{n=1}^{m}\left(1+\frac{r^n}{\chi_0^2}\right)^{-1/2}.
\]
Since $\ln(1+u)\le u$ for $u\ge0$,
\begin{equation}
  P_m\exp\left[-\frac{r^{m+1}}{2\chi_0^2(1-r)}\right]
  \le\Xinf\le P_m.
  \label{eq:cv-numerical-bound}
\end{equation}
At $\chi_0=1/2$, evaluating $P_{200}$ and using this tail bound gives
\begin{equation}
  \Xinf\approx0.0240828000652168.
  \label{eq:cv-number}
\end{equation}
The logarithmic tail bound at $m=200$ is less than $6.2\times10^{-25}$.
This value follows directly from the specified product rule and does
not rely on a fitted convergence curve.

\end{example}

\begin{lemma}[Width summability criterion]
\label{lem:cv-width}
For arbitrary integer widths $K_n\ge1$ under \eqref{eq:cv-rule},
\begin{equation}
  \Xinf>0\quad\Longleftrightarrow\quad
  \sum_{n=1}^{\infty}r^{K_n}<\infty.
  \label{eq:cv-summability}
\end{equation}
If the series is finite, then $K_n\to\infty$ and
\begin{equation}
  \XN-\Xinf
  \sim\frac{\Xinf}{2\chi_0^2}\sum_{n>N}r^{K_n}.
  \label{eq:cv-general-tail}
\end{equation}
\end{lemma}

\begin{proof}
Write $u_n=r^{K_n}/\chi_0^2$. The sequence $(u_n)$ is bounded by
$U=r/\chi_0^2$. For $0\le u\le U$,
\[
  \frac{u}{1+U}\le\ln(1+u)\le u.
\]
Consequently $a_n\asymp r^{K_n}$, with constants independent of $n$.
Theorem~\ref{thm:master} proves \eqref{eq:cv-summability}.
Summability implies $r^{K_n}\to0$, hence $K_n\to\infty$ and
$a_n\sim r^{K_n}/(2\chi_0^2)$. Comparing tails and applying
\eqref{eq:tail-equivalence} proves \eqref{eq:cv-general-tail}.
\end{proof}

\begin{theorem}[Logarithmic width threshold]
\label{thm:cv-log}
Let $b=-\ln r>0$ and choose
\begin{equation}
  K_n=\left\lceil\gamma\ln(n+1)\right\rceil,
  \qquad \gamma>0,\qquad \beta=b\gamma.
  \label{eq:log-width}
\end{equation}
Then
\begin{equation}
  \Xinf>0
  \quad\Longleftrightarrow\quad
  \beta>1
  \quad\Longleftrightarrow\quad
  \gamma>\frac1{-\ln(1-\chi_0^2)}.
  \label{eq:log-width-threshold}
\end{equation}
For $\beta>1$,
\begin{equation}
  \XN-\Xinf\asymp N^{-(\beta-1)}.
  \label{eq:log-width-rate}
\end{equation}
For $0<\beta<1$,
\begin{equation}
  -\ln\XN\asymp N^{1-\beta},
  \label{eq:log-width-subcritical}
\end{equation}
and for $\beta=1$,
\begin{equation}
  -\ln\XN\asymp\ln N.
  \label{eq:log-width-critical}
\end{equation}
\end{theorem}

\begin{proof}
The definition of the ceiling gives
\[
  \gamma\ln(n+1)\le K_n<\gamma\ln(n+1)+1.
\]
Since $0<r<1$, it follows that
\begin{equation}
  r(n+1)^{-\beta}\le r^{K_n}\le(n+1)^{-\beta}.
  \label{eq:rounding-bound}
\end{equation}
Lemma~\ref{lem:cv-width} therefore gives $a_n\asymp n^{-\beta}$.
The summability threshold is exactly $\beta>1$. In that regime,
$R_N\asymp N^{1-\beta}$, and \eqref{eq:exact-tail-error} yields
\eqref{eq:log-width-rate}. If $0<\beta<1$, the partial sums satisfy
$S_N\asymp N^{1-\beta}$; if $\beta=1$, they satisfy
$S_N\asymp\ln N$. Equation~\eqref{eq:exact-exp} proves the remaining
claims.
\end{proof}

\yaqi{These results show how the width schedule controls the tail of the effective loss. Under the stated CV concentration rule, a linearly increasing width yields exponential convergence, while logarithmic width growth can yield a positive limit with an algebraic convergence rate. The latter uses fewer resources in the width schedule but converges more slowly.}

The bounded factor introduced by integer rounding need not converge.
For this reason, Theorem~\ref{thm:cv-log} states two-sided asymptotic
bounds rather than an unproved limiting prefactor. In particular,
\eqref{eq:log-width-critical} implies polynomial upper and lower bounds
with positive exponents, but it does not identify a single exact
exponent through the displayed estimates alone.

The threshold in Theorem~\ref{thm:cv-log}
is expressed in terms of the effective chain
length $N$. Its interpretation in terms of the
total number of elementary resources requires
the separate resource-counting relations
derived below.

For the linear schedule $K_n=n$,
\begin{equation}
  M_N=\frac{N(N+1)}2.
  \label{eq:linear-resources}
\end{equation}
For the logarithmic schedule \eqref{eq:log-width},
\begin{equation}
  M_N=\gamma N\ln N+O(N).
  \label{eq:log-resources}
\end{equation}
Indeed, $\sum_{n=1}^{N}\ln(n+1)=N\ln N+O(N)$, and rounding
contributes at most $N$. Thus a logarithmic width schedule above its
threshold supports a positive limiting entanglement with $O(N\ln N)$
source states, whereas the linear schedule uses $O(N^2)$.
The corresponding convergence rates are algebraic and exponential,
respectively, in the effective length $N$.

These schedules describe nested network families: adding the next block
does not change the previously chosen widths. A construction that
replaces every existing block by a wider block whenever $N$ increases
would be a different family and would require its own limit analysis.

\section{Discrete-variable networks and finite-size scaling}
\label{sec:dv}

We now take the DV concentration rule introduced
in~\cite{DET2023,Percolation_ConPT2021} and restated in~\cite{HeHouZhao}. The
underlying concentration protocols are those
of~\cite{concentration1996_1,concentration1996_2,SCP1999,Nielsen1999}. Each
source is a pure two-qubit state of concurrence~\cite{Hill1997} $c\in[0,1]$,
and each of the $N$ identical parallel blocks has integer width $K\ge1$. Define
\begin{equation}
  \lambda(c)=\frac{1+\sqrt{1-c^2}}2,
  \qquad q_K(c)=\lambda(c)^K.
  \label{eq:dv-lambda}
\end{equation}
The effective concurrence after concentration is
\begin{equation}
  g_K(c)=
  \begin{cases}
    2\sqrt{q_K(c)(1-q_K(c))},&q_K(c)>1/2,\\
    1,&q_K(c)\le1/2.
  \end{cases}
  \label{eq:dv-g}
\end{equation}
The series rule gives
\begin{equation}
  \CN(c)=g_K(c)^N.
  \label{eq:dv-product}
\end{equation}
The width $K$ is held fixed as $N\to\infty$ unless another limit is
explicitly stated.

\subsection{Saturation threshold and attenuation length}

The condition $q_K(c)=1/2$ is equivalent to $\lambda(c)=t_K$, where
\begin{equation}
  t_K=2^{-1/K},\qquad c_*(K)=2\sqrt{t_K(1-t_K)}.
  \label{eq:dv-threshold}
\end{equation}
Because $\lambda(c)$ is decreasing, one has $g_K(c)<1$ for
$0\le c<c_*(K)$, and $g_K(c)=1$ for $c\ge c_*(K)$. Hence
\begin{equation}
  \Cinf(c)=
  \begin{cases}
    0,&0\le c<c_*(K),\\
    1,&c_*(K)\le c\le1.
  \end{cases}
  \label{eq:dv-limit}
\end{equation}
In particular, equality at the threshold belongs to the saturated
regime. At every finite $N$, $\CN(c)$ is continuous.

For $0<c<c_*(K)$, define the attenuation length, measured in effective
series segments, by
\begin{equation}
  \xi_K(c)=\frac1{-\ln g_K(c)}.
  \label{eq:dv-length}
\end{equation}
Then $\CN(c)=\exp[-N/\xi_K(c)]$ exactly. This is an attenuation length
for the specified product model; it is not assumed to be a spatial
correlation length in the sense of~\cite{correlation_length_2000} for an
arbitrary random network.

\subsection{The critical \yaqi{region} for fixed width at least two}

\begin{theorem}[Quadratic attenuation and the scaling function]
\label{thm:dv-scaling}
Fix an integer $K\ge2$ and abbreviate $t=t_K$ and $c_*=c_*(K)$.
Define
\begin{equation}
  B_K=\frac{Kc_*}{4t(2t-1)},\qquad
  A_K=2B_K^2
      =\frac{K^2c_*^2}{8t^2(2t-1)^2}>0.
  \label{eq:dv-coefficients}
\end{equation}
As $c\uparrow c_*$ from below,
\begin{equation}
  -\ln g_K(c)
  =A_K(c_*-c)^2+O((c_*-c)^3),
  \label{eq:dv-quadratic}
\end{equation}
and
\begin{equation}
  \xi_K(c)\sim A_K^{-1}(c_*-c)^{-2}.
  \label{eq:dv-xi-exponent}
\end{equation}
For every fixed $x\in\R$,
\begin{equation}
\begin{aligned}
  \lim_{N\to\infty}\CN\left(c_*-\frac{x}{\sqrt N}\right)
  &=\mathcal F_K(x),\\
  \mathcal F_K(x)&=\exp[-A_K(x_+)^2],
  \qquad x_+=\max\{x,0\}.
\end{aligned}
  \label{eq:dv-scaling-function}
\end{equation}
Consequently, the transition \yaqi{region} below saturation has width
$O(N^{-1/2})$ in the source concurrence.
\end{theorem}

\begin{proof}
Since $K\ge2$, one has $1/2<t<1$ and $c_*<1$. Therefore
$\lambda$ and $q_K$ are smooth in a neighborhood of $c_*$. Also,
\[
  \lambda'(c)=-\frac{c}{2\sqrt{1-c^2}},\qquad
  \sqrt{1-c_*^2}=2t-1.
\]
Using $t^K=1/2$, we obtain
\[
  q_K'(c_*)=Kt^{K-1}\lambda'(c_*)
  =-\frac{Kc_*}{4t(2t-1)}=-B_K.
\]
Writing $c=c_*-\eps$ with $\eps>0$ gives
\begin{equation}
  q_K(c)=\frac12+B_K\eps+O(\eps^2).
  \label{eq:dv-q-expansion}
\end{equation}
Let $h=q_K(c)-1/2$. On the nonsaturated side,
\[
  g_K(c)=\sqrt{1-4h^2},\qquad
  -\ln g_K(c)=-\tfrac12\ln(1-4h^2)
  =2h^2+O(h^4).
\]
Substituting \eqref{eq:dv-q-expansion} proves
\eqref{eq:dv-quadratic}, and inversion proves
\eqref{eq:dv-xi-exponent}.

If $x>0$, substitute $\eps=x/\sqrt N$ into
\eqref{eq:dv-quadratic} to obtain
\[
  -N\ln g_K\left(c_*-\frac{x}{\sqrt N}\right)
  =A_Kx^2+O(N^{-1/2}).
\]
Equation~\eqref{eq:dv-product} gives the desired limit. If $x\le0$,
the argument is on or above $c_*$ and remains at most one for all
sufficiently large $N$, so $g_K=1$ exactly. This proves the full
scaling function.
\end{proof}

\yaqi{Near the saturation threshold, the attenuation rate is quadratic in $c_*-c$. Consequently, the finite-size exponent remains nontrivial when $N(c_*-c)^2$ is of order one, which produces the \yaqi{critical scaling regime of order} $N^{-1/2}$ and the scaling function in \eqref{eq:dv-scaling-function}. The width-one case has a different \yaqi{critical region} because its attenuation rate vanishes linearly at the threshold.}

\begin{remark}
\label{rem:fss}
The \yaqi{critical region} \eqref{eq:dv-scaling-function} is the deterministic analogue of the
classical finite-size scaling ansatz $P=L^{-\beta/\nu}f(L/\xi)$
\cite{Classical_percolation1994,Binder1992,M_E_Fisher_1967}: the scaling variable is
$\sqrt{N}(c_*-c)$ rather than $L^{1/\nu}(p-p_c)$, and the limiting function is
explicit rather than universal. No exponent is inferred for lattice
percolation; the exponent $1/2$ is selected by the quadratic contact of $g_K$
with its saturated value.
\end{remark}

For instance, $K=2$ gives
\[
  c_*(2)=\sqrt{2\sqrt2-2}\approx0.9101797211,
  \qquad A_2=2+2\sqrt2.
\]
The exponent two in \eqref{eq:dv-xi-exponent} originates from the
quadratic contact of $g_K(c)$ with its saturated value. It is specific
to this concentration rule and fixed-width regime; no assertion of a
universal percolation exponent is needed.

\begin{proposition}[The width-one boundary case]
\label{prop:dv-width-one}
For $K=1$, one has $g_1(c)=c$ and $c_*(1)=1$. Thus
\begin{equation}
  \CN(c)=c^N,\qquad
  \xi_1(c)\sim(1-c)^{-1}\quad(c\uparrow1).
  \label{eq:dv-width-one}
\end{equation}
For every fixed $x\ge0$,
\begin{equation}
  \lim_{N\to\infty}\CN(1-x/N)=e^{-x}.
  \label{eq:dv-width-one-window}
\end{equation}
Hence the critical \yaqi{region} is $O(N^{-1})$, not $O(N^{-1/2})$.
\end{proposition}

\begin{proof}
The identity $2\sqrt{\lambda(c)(1-\lambda(c))}=c$ proves the
first assertion. The remaining statements follow from
$-\ln c\sim1-c$ and $(1-x/N)^N\to e^{-x}$.
\end{proof}

\subsection{Critical width for weak source entanglement}

\begin{proposition}[Width required for saturation]
\label{prop:dv-critical-width}
For a fixed source concurrence $c\in(0,1]$, the smallest positive
integer width producing saturation is
\begin{equation}
  K_c(c)=\left\lceil\frac{\ln2}{-\ln\lambda(c)}\right\rceil.
  \label{eq:dv-critical-width}
\end{equation}
As $c\downarrow0$,
\begin{equation}
  K_c(c)\sim\frac{4\ln2}{c^2}.
  \label{eq:dv-weak-c}
\end{equation}
Equivalently, as $K\to\infty$,
\begin{equation}
  c_*(K)\sim2\sqrt{\frac{\ln2}{K}}.
  \label{eq:dv-large-k}
\end{equation}
\end{proposition}

\begin{proof}
Saturation is equivalent to $\lambda(c)^K\le1/2$, or
$K\ge\ln2/[-\ln\lambda(c)]$. This proves
\eqref{eq:dv-critical-width}, including equality at the threshold.
Taylor expansion at $c=0$ gives
\[
  \lambda(c)=1-\frac{c^2}{4}+O(c^4),\qquad
  -\ln\lambda(c)=\frac{c^2}{4}+O(c^4).
\]
The ceiling changes the result by less than one, which proves
\eqref{eq:dv-weak-c}. Finally,
$t_K=\exp[-(\ln2)/K]=1-(\ln2)/K+O(K^{-2})$.
Substitution into \eqref{eq:dv-threshold} proves
\eqref{eq:dv-large-k}.
\end{proof}

\section{A recursive model for arbitrary Series-Parallel networks}\label{sec:calculus}
\begin{definition}[Network and reduction tree]
A two-terminal SP network is constructed from an edge by repeatedly composing
edge-disjoint two-terminal subnetworks in series or in parallel
\cite{Series_parallel1965}. Series
composition identifies consecutive terminals; parallel composition identifies
all left terminals and all right terminals. Apart from these identifications,
the constituent subnetworks have disjoint vertices. A finite rooted tree
$\cal T$ records this construction. Its leaves are elementary resource states;
each internal vertex has at least two children and is labeled $S$ or $P$.
The arity and grouping of every operation are part of the specified protocol.
An operation of arity one is interpreted as the identity and omitted from
the tree.
\end{definition}

Each leaf has a normalized value $x\in[0,1]$, interpreted as concurrence in the
DV model or ratio negativity in the CV model. The elementary rules are
\begin{align}
 S(x_1,\ldots,x_k)&=\prod_{i=1}^k x_i,\label{eq:S}\\
 P_{{\rm DV}}(x_1,\ldots,x_k)&=G\left(\sum_{i=1}^k w(x_i)\right),\label{eq:PD}\\
 \lambda(x)&=\frac{1+\sqrt{1-x^2}}2,\qquad w(x)=-\ln\lambda(x),\notag\\
 G(z)&=\begin{cases}2\sqrt{e^{-z}(1-e^{-z})},&0\le z<\ln2,\\
 1,&z\ge\ln2,
 \end{cases}\label{eq:G}\\
 P_{{\rm CV}}(x_1,\ldots,x_k)&=
 \left(1+\frac{\prod_{i=1}^k(1-x_i^2)}{\max_i x_i^2}\right)^{-1/2}.
 \label{eq:PC}
\end{align}
We set $P_{{\rm CV}}(0,\ldots,0)=0$, its continuous extension. Evaluation from the
leaves to the root gives $F_{\cal T}(\boldsymbol{x})$. For a family ${\cal T}_N$,
write $E_{{\rm SC}}(N)=F_{{\cal T}_N}(\boldsymbol{x}_N)$ \yaqi{with $\boldsymbol{x_N}=(x_1,x_2,...,x_N)^T$}. The label $N$ is an index
until a length, depth, or resource count is specified.

\begin{remark}[Protocol closure and grouping]\label{rem:grouping}
The rules assume that each child is reduced to a state in the class on which
the next operation acts. This closure is a model assumption, especially for
the CV concentration rule. CV grouping cannot be discarded. Four inputs
$x_i=1/2$ give $P_{{\rm CV}}(x_1,x_2,x_3,x_4)^2=64/145$, whereas pairing them first
and then combining the two outputs gives $52/133$. Both are valid evaluations
of their specified trees, but they are different protocols on the same parallel
resources. We therefore retain the tree, including operation arities, rather
than assume a graph-invariant CV answer.
\end{remark}

\begin{theorem}[Exact loss recursion and monotonicity]\label{thm:recursion}
All three maps in \eqref{eq:S}--\eqref{eq:PC} are continuous and
coordinatewise nondecreasing on their closed domains. At every vertex put
\yaqi{$a_i=-\ln x_i$}, with $-\ln0=+\infty$. Then
\begin{align}
 a_S&=\sum_i a_i,\label{eq:lossS}\\
 a_{P,{\rm DV}}&=\begin{cases}
 -\tfrac12\ln\bigl(4e^{-z}(1-e^{-z})\bigr),&0<z<\ln2,\\
 0,&z\ge\ln2,\\ +\infty,&z=0,
 \end{cases}\quad z=\sum_i w(e^{-a_i}),\label{eq:lossD}\\
 a_{P,{\rm CV}}&=\tfrac12\ln(1+U),\qquad
 U=e^{2\min_i a_i}\prod_i(1-e^{-2a_i}),\label{eq:lossC}
\end{align}
where the last expression is used when some child is nonzero; all-zero children
give $a_{P,{\rm CV}}=+\infty$.
\yaqi{Let $A_N$ denote the logarithmic loss at the root of the reduction tree $\mathcal{T}_N$, obtained recursively from the leaf values using Eqs.~\eqref{eq:lossS}--\eqref{eq:lossC}. Equivalently, $A_N=-\ln F_{\mathcal{T}_N}(\boldsymbol{x_N})$, with $A_N=+\infty$ when $F_{\mathcal{T}_N}(\boldsymbol{x_N})=0$. Then}
\begin{equation}E_{{\rm SC}}(N)=e^{-A_N}.\label{eq:rootloss}\end{equation}
\end{theorem}
\begin{proof}
The series statement is immediate. The function $w$ is increasing; $G$ is
increasing up to $\ln2$ and constant thereafter. For CV, increasing an input
increases $M=\max_i x_i^2$ and decreases $D=\prod_i(1-x_i^2)$, so it increases
$M/(M+D)$. At the all-zero vector, $M\to0$ and $D\to1$, proving continuity
there. The other continuity statements follow from the displayed formulas.
Taking negative logarithms proves the recursion, and induction on the tree
proves \eqref{eq:rootloss}.
\end{proof}

\begin{proposition}[General replacement for the product error identity]
\label{prop:rooterror}
A family has a limit if and only if $A_N$ converges in $[0,+\infty]$.
\yaqi{Let $E_\infty=\lim\limits_{N\to\infty}E_{\rm SC}(N)$.} If $A_N\to+\infty$, then $E_\infty=0$ and $\Delta_N=e^{-A_N}$.
If $A_N\to A_\infty<\infty$, then $E_\infty=e^{-A_\infty}>0$ and
\begin{equation}
 \Delta_N:=|E_{{\rm SC}}(N)-E_\infty|
 =E_\infty\left|e^{-(A_N-A_\infty)}-1\right|.
 \label{eq:generalerror}
\end{equation}
Consequently $\Delta_N\sim E_\infty|A_N-A_\infty|$ along indices with
$A_N\ne A_\infty$. Saturation means $A_N\to0$.
\end{proposition}
\begin{proof}
The exponential is a continuous bijection from the extended half-line to
$[0,1]$ with reversed order. The error identity follows by factoring
$e^{-A_\infty}$; the equivalent follows from $e^{-h}-1\sim-h$.
\end{proof}

\begin{remark}[Why summing all edge losses is incorrect]
For a parallel bundle of $K$ fixed DV inputs $c>0$, the sum of elementary losses
$K(-\ln c)$ diverges with $K$, but the output becomes exactly one once
$K w(c)\ge\ln2$. Thus the source's summability criterion must be applied to
serial module losses, not to all edges of an arbitrary SP graph. Similarly,
having every elementary edge bounded above by a constant below one does not
imply extinction on a growing SP family.
\end{remark}

\subsection{Certified limits and propagation of errors}\label{sec:errors}
\begin{theorem}[Interval and influence bounds on any tree]\label{thm:interval}
Suppose each leaf value belongs to an interval $[l_i,u_i]$. Evaluate the same
tree at the vectors $\boldsymbol l$ and $\boldsymbol u$. Then
\begin{equation}
 F_{\cal T}(\boldsymbol l)\le F_{\cal T}(\boldsymbol x)
 \le F_{\cal T}(\boldsymbol u).\label{eq:interval}
\end{equation}
More quantitatively, suppose exact and approximate vertex values satisfy
\begin{equation}
 \epsilon_v\le b_v+\sum_{i\text{ child of }v} L_{vi}\epsilon_i,
 \qquad L_{vi}\ge0,\quad b_v\ge0.\label{eq:localerror}
\end{equation}
For the root $o$, let $W_v$ be the product of the $L$'s along the unique path
from $o$ to $v$, with $W_o=1$. Then
\begin{equation}
 \epsilon_o\le
 \sum_{v\text{ internal}} W_v b_v+
 \sum_{v\text{ leaf}}W_v\epsilon_v.\label{eq:influence}
\end{equation}
The constants may be chosen as bounds on partial derivatives on the relevant
input boxes when those bounds are finite. The interval assertion requires no
differentiability.
\end{theorem}
\begin{proof}
Equation \eqref{eq:interval} follows by induction using monotonicity.
Substitution of \eqref{eq:localerror} into its parent inequality, continuing to
the leaves, gives \eqref{eq:influence}. Derivative bounds imply the local
inequality by varying coordinates one at a time and using the mean value
theorem. Near a singular boundary one can use \eqref{eq:interval} instead of
asserting an unavailable Lipschitz constant.
\end{proof}

\begin{corollary}[An infinite-tree criterion]\label{cor:infinite}
Consider a locally finite infinite SP reduction tree with fixed values at its
terminal leaves. At depth $n$, replace unexpanded frontier subtrees by $0$ to
obtain $l_n$, and by $1$ to obtain $u_n$, at the root. Then $l_n$ is
nondecreasing, $u_n$ is nonincreasing, and $l_n\le u_n$. If
$u_n-l_n\to0$, every completion with frontier values in $[0,1]$ has the same
root limit $E_\infty$. \yaqi{For any such completion, let $E_n$ denote its root output at depth $n$, obtained by
assigning admissible values in $[0,1]$
to the frontier subtrees. Then}
\begin{equation}|E_n-E_\infty|\le u_n-l_n.\end{equation}
If every internal vertex satisfies $\sum_i L_{vi}\le q<1$ on the comparison
boxes and the frontier lies at depth $n$, its contribution is at most $q^n$.
\end{corollary}
\begin{proof}
Refining a frontier replaces a lower value $0$ by a value at least $0$, and
an upper value $1$ by a value at most $1$. Monotonicity proves nesting.
All completions lie in these nested intervals, giving the assertion. The sum
of frontier influence weights is at most $q^n$ by induction on depth.
\end{proof}
This is a sufficient condition for independence of the boundary completion,
not a necessary condition for convergence under one chosen boundary rule.
For example, a series product can converge under terminal value $1$ even when
the interval obtained by allowing terminal value $0$ does not collapse.

\begin{example}[A growing family without a limit]
Fix $c\in(0,1)$. At even indices take a path of $N$ edges, and at odd indices
take $N$ parallel edges, all of value $c$. Each graph is SP and uses $N$
resources. The even outputs approach zero, while the odd outputs approach one
in both models. Thus the existence of $E_\infty$ requires a family hypothesis;
the SP property alone is insufficient.
\end{example}

\subsection{Serial sequences of arbitrary SP modules}\label{sec:serial}
Let $H_1,H_2,\ldots$ be arbitrary finite SP modules, with their own topologies,
edge values, and reduction trees. Write $e_n=F_{H_n}(\boldsymbol{x}_n)\in(0,1]$.
The family in this section is
\begin{equation}
 G_N=S(H_1,\ldots,H_N),\qquad E_N=\prod_{n=1}^N e_n.
 \label{eq:moduleproduct}
\end{equation}
Previously chosen modules are not changed when $N$ grows. This extends a
parallel-then-series chain by allowing unlimited internal alternation in
each module. It does not assert that every growing SP family has this form.

\begin{theorem}[Module loss and tail theorem]\label{thm:tail}
Put $d_n=1-e_n$, $a_n=-\ln e_n$, and $S_N=\sum_{n=1}^N a_n$.
Then $E_N=e^{-S_N}$ decreases to a limit, and
\begin{equation}
 E_\infty>0\quad\Longleftrightarrow\quad
 \sum_n a_n<\infty\quad\Longleftrightarrow\quad\sum_n d_n<\infty.
 \label{eq:summability}
\end{equation}
If the sums diverge, $\Delta_N=E_N=e^{-S_N}$. If they converge, define
$R_N=\sum_{n>N}a_n$ and $D_N=\sum_{n>N}d_n$. Then
\begin{align}
 \Delta_N&=E_\infty(e^{R_N}-1),\label{eq:tailid}\\
 E_\infty D_N&\le\Delta_N\le E_ND_N\le D_N.\label{eq:tailbound}
\end{align}
If infinitely many $d_n$ are positive,
\begin{equation}\Delta_N\sim E_\infty R_N\sim E_\infty D_N.\label{eq:tailequiv}\end{equation}
If $d_n=0$ eventually, the error is eventually zero. A zero module output
instead gives finite-step extinction.
\end{theorem}
\begin{proof}
For $0<x\le1$,
$1-x\le-\ln x\le(1-x)/x$. Summability of defects forces $e_n\to1$,
so eventually $a_n\le2d_n$, proving \eqref{eq:summability}. The exact error
identity follows from $S_\infty=S_N+R_N$. The lower bound uses
$e^{R_N}-1\ge R_N\ge D_N$. For the upper bound, the finite inequality
$1-\prod(1-d_n)\le\sum d_n$, followed by a limit, gives
$\Delta_N=E_N(1-\prod_{n>N}e_n)\le E_ND_N$.
Finally $-\ln(1-d_n)/d_n\to1$ at nonzero defects; uniform comparison on
tails gives $R_N\sim D_N$. Also $e^{R_N}-1\sim R_N$.
\end{proof}

\begin{proposition}[Exponential regimes and absence of a universal rate]
\label{prop:exp}
For \eqref{eq:moduleproduct}, the following hold.
\begin{enumerate}[label=(\roman*),leftmargin=*]
\item If $e_n=\yaqi{a}\in(0,1)$, then $E_N=\exp(-N/\xi)$ with
$\xi=(-\ln \yaqi{a})^{-1}$.
\item If $e_n\le q<1$ eventually, then $\Delta_N=O(q^N)$ and $E_\infty=0$.
\item If $S_N/N\to\mu\in(0,\infty)$, then
$E_N=\exp[-\mu N+o(N)]$. In particular this holds with $\mu=-\ln \yaqi{a}$ if
$e_n\to \yaqi{a}\in(0,1)$.
\item Any positive nonincreasing sequence $u_N\le1$ can occur as $E_N$,
even with every $H_n$ a copy of a prescribed fixed SP motif and with tunable
homogeneous source values inside each copy.
\end{enumerate}
\end{proposition}
\begin{proof}
The first three claims follow by multiplying the factors, bounding the tail
factors by $q$, and taking logarithms, respectively. For the last claim set
$u_0=1$ and $e_n=u_n/u_{n-1}$. For a fixed motif $H$, its homogeneous response
$f_H(x)=F_H(x,\ldots,x)$ is continuous with $f_H(0)=0$ and $f_H(1)=1$.
The intermediate value theorem supplies an input for each desired $e_n$.
\end{proof}
The third assertion is a logarithmic equivalent. It does not imply
$E_N\sim Ce^{-\mu N}$ without stronger control of $S_N-\mu N$.

\begin{theorem}[Power-law module defects]\label{thm:module-power}
If $d_n\sim a n^{-p}$ with $a,p>0$, then
\begin{align}
 0<p<1:&\quad E_\infty=0,\qquad
 E_N=\exp\left[-\frac{a}{1-p}N^{1-p}(1+o(1))\right];\label{eq:pbelow}\\
 p=1:&\quad E_\infty=0,\qquad E_N=N^{-a+o(1)};\label{eq:pequal}\\
 p>1:&\quad E_\infty>0,\qquad
 \Delta_N\sim\frac{aE_\infty}{p-1}N^{1-p}.\label{eq:pabove}
\end{align}
If $p=1$ and $d_n=a/n+O(n^{-1-\eta})$ for some $\eta>0$, then
$E_N\sim C N^{-a}$ for a constant $C>0$.
\end{theorem}
\begin{proof}
Since $a_n\sim d_n$, integral comparison gives
$S_N\sim aN^{1-p}/(1-p)$ for $p<1$, $S_N=a\ln N+o(\ln N)$ for $p=1$,
and $R_N\sim aN^{1-p}/(p-1)$ for $p>1$. Apply Theorem~\ref{thm:tail}.
Under the stronger assumption at $p=1$,
$a_n-a/n=O(n^{-1-\eta})+O(n^{-2})$ is summable, and
$S_N=a\ln N+B+o(1)$ for a finite $B$. Take $C=e^{-B}$.
\end{proof}
The exponent in \eqref{eq:pbelow} cannot in general be replaced by an
asymptotic ratio to $\exp[-aN^{1-p}/(1-p)]$. At $p=1$, a defect
$a/n+b/(n\ln n)$ for sufficiently large $n$ yields
$E_N\sim C N^{-a}(\ln N)^{-b}$: the difference between its log loss and
$a/n+b/(n\ln n)$ is summable, and integral comparison gives the two
logarithmic partial sums up to convergent constants.

\begin{corollary}[One-sided module resources and exact benchmarks]
\label{cor:onesided}
If $e_n\ge1-(n+1)^{-p}$ for $p>1$, then
\begin{equation}
 E_\infty>0,\qquad 0\le\Delta_N\le\frac{(N+1)^{1-p}}{p-1}.
\end{equation}
For modules tuned to $e_n=1-(n+1)^{-1}$, $E_N=(N+1)^{-1}$.
For modules tuned to $e_n=1-(n+1)^{-2}$,
\begin{equation}E_N=\frac{N+2}{2(N+1)},\quad E_\infty=\frac12,
 \quad\Delta_N=\frac1{2(N+1)}.\end{equation}
\end{corollary}
\begin{proof}
Bound $D_N$ by $\int_{N+1}^{\infty}x^{-p}d x$ and use
\eqref{eq:tailbound}. The two products telescope. The tuning of an arbitrary
fixed motif is justified by Proposition~\ref{prop:exp}(iv).
\end{proof}

\subsection{Closure under arbitrary finite SP compositions}\label{sec:closure}
The preceding families can now be combined in any fixed finite SP template,
allowing series of parallel combinations of series of arbitrary subnetworks,
and every further finite alternation.

\begin{theorem}[Limits, positivity, and first-order transfer]
\label{thm:closure}
Let $\cal H$ be a fixed finite SP template whose $m$ leaves are replaced by
families $B_{i,N}$ with outputs $x_{i,N}\to l_i$. Then
\begin{equation}E_N\longrightarrow E_\infty=F_{\cal H}(\boldsymbol l).
 \label{eq:closurelimit}\end{equation}
The positivity criterion is recursive: a series output is positive exactly
when every child limit is positive; a parallel output is positive exactly when
at least one child limit is positive. The criterion for a unit limit is:
\begin{itemize}[leftmargin=*]
\item series: every child limit is one;
\item DV parallel: $\sum_i w(l_i)\ge\ln2$;
\item CV parallel: at least one child limit is one.
\end{itemize}
If $F_{\cal H}$ is differentiable at $\boldsymbol l$ and
$x_{i,N}=l_i+b_i r_N+o(r_N)$ with $r_N\downarrow0$, then
\begin{equation}
 E_N-E_\infty=r_N\sum_i\partial_iF_{\cal H}(\boldsymbol l)b_i+o(r_N).
 \label{eq:gradient}
\end{equation}
\yaqi{Here, $\partial_i F_{\mathcal H}$
denotes the partial derivative with respect
to the $i$th input variable.}
If all local maps along the corresponding root-to-leaf path are differentiable at the relevant inputs, each partial derivative of $F_{\cal H}$ is given by the product of the corresponding local partial derivatives along that path.
If the coefficient in \eqref{eq:gradient}
is nonzero, it gives an asymptotic equivalent for the absolute error.
\end{theorem}
\begin{proof}
Continuity and induction give \eqref{eq:closurelimit}. The positivity and
saturation assertions follow directly from the elementary maps; in the CV
case the output is one exactly when $D=0$ and $M>0$. The expansion is the
definition of differentiability, and the derivative formula is the chain
rule on a tree. No first-order equivalent is asserted when the coefficient
vanishes or when differentiability fails.
\end{proof}
Thus an extinguishing serial branch can be bypassed by a surviving parallel
branch. Applying the condition $\sum d_n<\infty$ to every branch would be
unnecessarily strong. For a series of finitely many positive-limit chains,
their positive convergence errors add at first order after multiplication by
the other limits; the slowest nonzero rate governs the result. At DV saturation
the first derivative can vanish, so a separate boundary expansion is needed.

\begin{theorem}[Scaling rules near zero and CV saturation]
\label{thm:tropical}
Suppose inputs to a fixed finite template have
$x_{i,N}\sim b_i r_N^{\alpha_i}$, with $b_i,\alpha_i>0$ and $r_N\to0$.
Then its output is $\sim b_o r_N^{\alpha_o}$, found by the following recursion:
\begin{align}
 {\rm Series}~(S):&\quad \alpha_o=\sum_i\alpha_i,\qquad b_o=\prod_i b_i;\notag\\
 P_{\rm DV}:&\quad \alpha_o=\min_i\alpha_i,\qquad
 b_o=\left(\sum_{\alpha_i=\alpha_o} b_i^2\right)^{1/2};\label{eq:smallrules}\\
 P_{{\rm CV}}:&\quad \alpha_o=\min_i\alpha_i,\qquad
 b_o=\max_{\alpha_i=\alpha_o}b_i.\notag
\end{align}
For CV inputs with $1-x_{i,N}\sim b_i r_N^{\alpha_i}$, the output deficit
obeys instead
\begin{align}
 S:&\quad \alpha_o=\min_i\alpha_i,\quad
 b_o=\sum_{\alpha_i=\alpha_o}b_i;\label{eq:nearonerules}\\
 P_{{\rm CV}}:&\quad \alpha_o=\sum_i\alpha_i,\quad
 b_o=2^{k-1}\prod_i b_i.\notag
\end{align}
For a DV parallel gate with at least two child limits equal to one, saturation
is exact for all sufficiently large $N$.
\end{theorem}
\begin{proof}
As all inputs approach zero,
$w(x)=x^2/4+O(x^4)$ and $G(z)=2\sqrt z(1+O(z))$, so
$P_{\rm DV}(\boldsymbol x)\sim(\sum_i x_i^2)^{1/2}$.
For CV, $D\to1$, whence $P_{{\rm CV}}\sim\sqrt M=\max_i x_i$.
These identities and the product rule give \eqref{eq:smallrules}.
Near one, write $\delta_i=1-x_i$.
Series composition has deficit $\sim\sum_i\delta_i$; CV parallel composition
has $M\to1$, $D\sim2^k\prod_i\delta_i$, and
$1-(1+D/M)^{-1/2}\sim D/2$, proving \eqref{eq:nearonerules}.
Two unit DV limits make the limiting sum of $w$ at least $2\ln2$, strictly
inside the saturated region. Induction completes the proof.
\end{proof}

\begin{proposition}[DV threshold transfer]\label{prop:thresholdtransfer}
At a DV parallel gate put $z_N=\sum_i w(x_{i,N})$ and $z_c=\ln2$.
If $h_N=(z_c-z_N)_+\to0$, then
\begin{equation}
 1-G(z_N)=\tfrac12 h_N^2(1+O(h_N))\quad\text{when }h_N>0,
 \qquad G(z_N)=1\quad\text{when }h_N=0.\label{eq:quadraticG}
\end{equation}
In particular, a gap $h_N\sim a r_N^\eta$ yields a deficit
$\sim(a^2/2)r_N^{2\eta}$.
\end{proposition}
\begin{proof}
For $z=z_c-h$, write $e^{-z}=1/2+t$ with
$t=(e^h-1)/2=h/2+O(h^2)$. Then
$G(z)=\sqrt{1-4t^2}=1-2t^2+O(t^4)$.
\end{proof}
For example, if positive-limit chains decrease to child limits whose total
$w$ equals $\ln2$, all finite child values are above those limits; the gate
is already saturated. In this situation there is no nonzero quadratic tail
to fit. The direction of approach matters.

\subsection{CV networks with arbitrary subnetwork branches}\label{sec:CV}

In serial module $n$, let $B_{n,1},\ldots,B_{n,K_n}$ be arbitrary SP branches
with outputs $q_{n,j}\in(0,1]$. Combine them by one specified CV parallel gate
and then combine the resulting modules in series. Define
\begin{equation}
 M_n=\max_j q_{n,j}^2,\qquad D_n=\prod_j(1-q_{n,j}^2),\qquad
 U_n=D_n/M_n.\label{eq:U}
\end{equation}
This encompasses nonidentical, internally nested branches, and varying branch
topologies. Their actual outputs must first be evaluated recursively.

\begin{theorem}[Generalized CV summability and certified tails]
\label{thm:CVsum}
The effective module output and loss are
\begin{equation}
 e_n=(1+U_n)^{-1/2},\qquad a_n=\tfrac12\ln(1+U_n).
\end{equation}
Consequently
\begin{equation}E_\infty>0\quad\Longleftrightarrow\quad\sum_n U_n<\infty.
 \label{eq:CVcriterion}\end{equation}
If the sum is finite and infinitely many $U_n>0$, then
\begin{equation}\Delta_N\sim\frac{E_\infty}{2}\sum_{n>N}U_n.
 \label{eq:CVtail}\end{equation}
For every $m$ for which a finite tail bound $T_m\ge\sum_{n>m}U_n$ is known,
\begin{equation}
 E_m\exp(-T_m/2)\le E_\infty\le E_m.\label{eq:CVcertificate}
\end{equation}
\end{theorem}
\begin{proof}
The elementary parallel rule gives the two identities.
If $\sum U_n<\infty$, then $\sum\ln(1+U_n)<\infty$. Conversely,
summability of $\ln(1+U_n)$ implies $U_n\to0$, and eventually
$\ln(1+U_n)\ge U_n/2$. Apply Theorem~\ref{thm:tail} and
$a_n\sim U_n/2$ on nonzero tails. Finally
$0\le R_m\le\tfrac12\sum_{n>m}U_n\le T_m/2$, and
$E_\infty=E_me^{-R_m}$.
\end{proof}

\begin{corollary}[Nonidentical branches and logarithmic concentration]
\label{cor:weightedwidth}
Suppose $0<m_-\le M_n\le1$ and set
$W_n=-\sum_j\ln(1-q_{n,j}^2)$, with $W_n=+\infty$ if a branch is perfect.
Then $E_\infty>0$ if and only if $\sum_ne^{-W_n}<\infty$.
If, more specifically,
\begin{equation}W_n=\beta\ln(n+1)+O(1),\qquad \beta>0,\label{eq:Wlog}\end{equation}
then $E_\infty>0$ exactly when $\beta>1$. Moreover,
\begin{align}
 \beta>1:&\quad \Delta_N\asymp N^{1-\beta};\notag\\
 0<\beta<1:&\quad -\ln E_N\asymp N^{1-\beta};\label{eq:Wregimes}\\
 \beta=1:&\quad -\ln E_N\asymp\ln N.\notag
\end{align}
\end{corollary}
\begin{proof}
By \eqref{eq:U}, $e^{-W_n}\le U_n\le m_-^{-1}e^{-W_n}$.
Under \eqref{eq:Wlog}, $U_n\asymp n^{-\beta}$ and
$a_n\asymp n^{-\beta}$. Summability, partial-sum, and tail comparisons prove
the claims using Theorem~\ref{thm:CVsum}.
\end{proof}
The bounded remainder in \eqref{eq:Wlog} is significant. The weaker assertion
$W_n\sim\ln n$ does not decide the boundary case, since a $\ln\ln n$
correction can change summability. A width count $K_n$ alone is insufficient
when branch quality is not controlled.

Fix any finite SP branch $H$ with $m_H$ elementary resources, a specified
CV protocol, and effective output $q\in(0,1)$. Put $r=1-q^2$.
Taking $K_n$ independent copies of $H$ in module $n$ gives
\begin{equation}U_n=r^{K_n}/q^2.\label{eq:CVmotif}
\end{equation}
Thus the original single-edge source parameter is replaced by the exactly
computed response of an arbitrary SP subnetwork.

\begin{corollary}[Fixed, linear, and logarithmic branch multiplicities]
\label{cor:CVschedules}
For \eqref{eq:CVmotif}, the following statements hold.
\begin{enumerate}[label=(\roman*),leftmargin=*]
\item For $K_n=K$,
\begin{equation}
 E_N=(1+r^K/q^2)^{-N/2},\quad E_\infty=0,\quad
 \xi_K=\frac{2}{\ln(1+r^K/q^2)}\sim2q^2r^{-K}\quad(K\to\infty).
\end{equation}
\item For $K_n=n$, $E_\infty>0$ and
\begin{equation}\Delta_N\sim\frac{E_\infty}{2q^4}r^{N+1}.
 \label{eq:CVlinear}\end{equation}
The partial product $P_m=\prod_{n=1}^m(1+r^n/q^2)^{-1/2}$ satisfies
\begin{equation}
 P_m\exp\left[-\frac{r^{m+1}}{2q^2(1-r)}\right]
 \le E_\infty\le P_m.\label{eq:CVnumerical}
\end{equation}
For effective branch value $q=1/2$, this gives
$E_\infty\simeq0.0240828000652168$, with logarithmic tail bound below
$6.2\times10^{-25}$ at $m=200$.
\item For arbitrary positive integer $K_n$, $E_\infty>0$ exactly when
$\sum_n r^{K_n}<\infty$, and in that case
\begin{equation}\Delta_N\sim\frac{E_\infty}{2q^2}\sum_{n>N}r^{K_n}.
\end{equation}
\item For $K_n=\lceil\gamma\ln(n+1)\rceil$, let
$b=-\ln r$ and $\beta=b\gamma$. Then $E_\infty>0$ exactly when
$\gamma>1/b$, and the three regimes in \eqref{eq:Wregimes} hold.
\end{enumerate}
\end{corollary}
\begin{proof}
For a fixed width, multiply the identical factors and use
$\ln(1+t)\sim t$ for the large-$K$ equivalent. For a linear width,
$\sum_{n>N}U_n=r^{N+1}/[q^2(1-r)]=r^{N+1}/q^4$, and apply
Theorem~\ref{thm:CVsum}; its certificate gives \eqref{eq:CVnumerical}.
The arbitrary-width assertion follows from the same theorem. Finally
$r(n+1)^{-\beta}\le r^{K_n}\le(n+1)^{-\beta}$, so the last assertion
follows by comparison. Integer rounding need not yield a convergent
prefactor, and no such prefactor is claimed.
\end{proof}

If the branches $H$ have identical elementary input $\chi_0$, the parameter in
these formulas is $q=f_H(\chi_0)$, not $\chi_0$ itself. Replacing $q$ by the
elementary input without evaluating $H$ generally gives the wrong threshold.

\subsection{DV critical behavior of every fixed homogeneous SP motif}
\label{sec:DV}
Let $H$ be a fixed finite SP motif, let every elementary edge have concurrence
$c$, and write $f_H(c)$ for the response of its specified DV reduction tree.
All gates in this section use \eqref{eq:S} and \eqref{eq:PD}.

\begin{definition}
Let $b_H$ be the number of edges belonging to every terminal-to-terminal path
in $H$. These edges are called \emph{terminal bridges}. Let
\begin{equation}c_H=\inf\{c\in[0,1]:f_H(c)=1\}.\end{equation}
We refer to a motif with $b_H=0$ as having no terminal bridge.
\end{definition}

\begin{lemma}[Response regularity and threshold recursion]\label{lem:DVregular}
For every $H$, $f_H$ is continuous, $f_H(0)=0$, and $f_H(1)=1$.
On $(0,1)$ it is continuously differentiable with locally Lipschitz derivative.
It is strictly increasing wherever $f_H<1$, and $f_H'(c)>0$ whenever
$0<c<c_H$. It is identically one for $c\ge c_H$.
The threshold is computed recursively by
\begin{align}
 c_{\text{edge}}&=1,\qquad c_{S(H_1,\ldots,H_k)}=\max_i c_{H_i},\label{eq:DVct}\\
 c_{P(H_1,\ldots,H_k)}&=\text{the unique }c\in(0,1)
 \text{ such that }\sum_i w(f_{H_i}(c))=\ln2.\notag
\end{align}
At this parallel threshold every $f_{H_i}(c)$ lies strictly between zero and
one and has strictly positive derivative.
\end{lemma}
\begin{proof}
Continuity and endpoint values follow by induction. They also imply positivity
of every child response for $c>0$. At a parallel threshold a child value one
would contribute $\ln2$ by itself, and any other positive child would make
the sum larger than $\ln2$. Thus all children are below one there. Before
the threshold, the same observation applies. By induction their derivatives
are positive, and $w'>0$ on $(0,1)$; consequently the sum is strictly increasing
until it crosses $\ln2$. It starts at zero and ends at $k\ln2$, so this
crossing exists and is unique. Series thresholds are maxima, and a series
response below one has at least one child below one, giving positive derivative.

For regularity, away from saturation all maps being used have smooth arguments
in the open domains. The function $G$ is $C^1$ with locally Lipschitz derivative
at $\ln2$, since its left derivative is zero and its right branch is constant.
Although $w'$ is unbounded at input one, any parallel gate with a child equal
to one and another positive child is strictly saturated in a neighborhood of
that $c\in(0,1)$; its output is then locally constant. These observations and
induction give the claimed local regularity, including internal threshold
crossings.
\end{proof}

\begin{theorem}[A complete fixed-motif DV critical classification]
\label{thm:DVcritical}
For a fixed homogeneous SP motif $H$ the following alternatives are exhaustive.
\begin{enumerate}[label=(\roman*),leftmargin=*]
\item If $b_H=0$, then $c_H\in(0,1)$ and there is a constant $A_H>0$ such that
\begin{equation}
 -\ln f_H(c)=A_H(c_H-c)^2+O((c_H-c)^3),\qquad c\uparrow c_H.
 \label{eq:DVquadratic}
\end{equation}
For a parallel root, put $Z_H(c)=\sum_i w(f_{H_i}(c))$. Then
\begin{equation}A_H=\tfrac12[Z_H'(c_H)]^2.\label{eq:DVAp}\end{equation}
For a series root with $c_H<1$,
\begin{equation}A_H=\sum_{i:c_{H_i}=c_H}A_{H_i}.\label{eq:DVAs}\end{equation}
\item If $b_H\ge1$, then $c_H=1$ and, for all $c<1$ sufficiently close to one,
\begin{equation}f_H(c)=c^{b_H},\qquad -\ln f_H(c)\sim b_H(1-c).
 \label{eq:DVbridge}\end{equation}
\end{enumerate}
\end{theorem}
\begin{proof}
Terminal bridge counts satisfy $b_{\text{edge}}=1$, $b_S=\sum_i b_{H_i}$, and $b_P=0$. A parallel motif has threshold strictly below one by Lemma~\ref{lem:DVregular}; a series motif has the maximum child threshold. Induction therefore proves $c_H<1$ if and only if $b_H=0$.

For a parallel root, the lemma gives $Z_H'(c_H)>0$ and locally Lipschitz derivative, so, writing $\epsilon=c_H-c$, $\ln2-Z_H(c)=Z_H'(c_H)\epsilon+O(\epsilon^2)$. Proposition~\ref{prop:thresholdtransfer} and $-\ln(1-u)=u+O(u^2)$ give \eqref{eq:DVquadratic} and \eqref{eq:DVAp}. For a series root, children with
threshold strictly below $c_H$ are already equal to one in a left neighborhood of $c_H$. Add the logarithmic losses of the remaining children to obtain \eqref{eq:DVAs}. This proves (i) by induction.

Near $c=1$, every parallel-root submotif is exactly saturated. Replacing all such submotifs by value one leaves precisely the terminal bridges, each of value $c$, connected by series operations. Equivalently, induction using $b_S=\sum b_i$ and $b_P=0$ gives $f_H(c)=c^{b_H}$ on \yaqi{a common neighborhood}
of one. This proves (ii).
\end{proof}

\begin{corollary}[Finite-size \yaqi{critical regions} for serial repetitions of any motif]
\label{cor:DVwindows}
For $N$ identical copies of $H$ in series,
\begin{equation}
 C_N(c)=f_H(c)^N,\qquad
 C_\infty(c)=\begin{cases}0,&0\le c<c_H,\\1,&c_H\le c\le1.\end{cases}
 \label{eq:DVstep}
\end{equation}
For $0<c<c_H$ set $\xi_H(c)=1/[-\ln f_H(c)]$; then $C_N(c)=\exp[-N/\xi_H(c)]$ exactly.
If $b_H=0$,
\begin{align}
 \xi_H(c)&\sim A_H^{-1}(c_H-c)^{-2},\label{eq:DVxi}\\
 \lim_{N\to\infty}C_N(c_H-xN^{-1/2})
 &=\exp[-A_H(x_+)^2],\qquad x\in\R.\label{eq:DVwindow}
\end{align}
If $b_H\ge1$,
\begin{equation}
 \xi_H(c)\sim[b_H(1-c)]^{-1},\qquad
 \lim_{N\to\infty}C_N(1-x/N)=e^{-b_Hx},\quad x\ge0.
 \label{eq:DVwindowbridge}
\end{equation}
Equality at the threshold always belongs to the saturated phase.
\end{corollary}
\begin{proof}
The series rule gives \eqref{eq:DVstep}. In the first case substitute $\epsilon=x/\sqrt N$ into \eqref{eq:DVquadratic}; for $x>0$ the exponent is $A_Hx^2+O(N^{-1/2})$, and for $x\le0$ the output is one. In the bridge case use $f_H(c)=c^{b_H}$ near one and $(1-x/N)^{b_HN}\to e^{-b_Hx}$.
\end{proof}

\begin{example}[Recovery of fixed-width parallel blocks]\label{ex:K}
For $H=P(\text{edge},\ldots,\text{edge})$ of width $K\ge2$, let
$t=2^{-1/K}$. Then
\begin{equation}
 c_H=2\sqrt{t(1-t)},\qquad
 A_H=\frac{K^2c_H^2}{8t^2(2t-1)^2}.
\end{equation}
Indeed $Z_H=K w(c)$ and $w'(c)=c/[\sqrt{1-c^2}(1+\sqrt{1-c^2})]$; at $c_H$, $\sqrt{1-c_H^2}=2t-1$. For $K=2$, $c_H=\sqrt{2\sqrt2-2}$ and $A_H=2+2\sqrt2$. A width-one block is a single terminal bridge, recovering the \yaqi{critical region} $N^{-1}$.
\end{example}

\begin{example}[A nested motif and a bridge-induced change of exponent]
Let $H=P(S(e_1,e_2),S(e_3,e_4))$ with all edge values $c$. Then $f_H(c)=g_2(c^2)$, where $g_2$ is the width-two response of Example~\ref{ex:K}. If $c_*(2)=\sqrt{2\sqrt2-2}$, then \begin{equation}c_H=\sqrt{c_*(2)},\qquad A_H=4c_H^2(2+2\sqrt2).
\end{equation}
This follows by substituting $c_*(2)-c^2=2c_H(c_H-c)+O((c_H-c)^2)$ into the quadratic loss.
Adding one elementary edge in series gives $\widetilde H=S(e,H)$.
Now $b_{\widetilde H}=1$, $c_{\widetilde H}=1$, and $f_{\widetilde H}(c)=c$ near one, so its repeated-module \yaqi{critical region} is $N^{-1}$.
\end{example}

\begin{lemma}[Shortest paths determine the small-input response]
\label{lem:shortest}
Let $\ell_H$ be the shortest terminal-to-terminal path length, and $p_H$ the number of such shortest paths (counting distinct edge paths). For fixed $H$,
\begin{equation}
 f_{H,{\rm DV}}(c)\sim\sqrt{p_H}\,c^{\ell_H},\qquad
 f_{H,{\rm CV}}(c)\sim c^{\ell_H},\qquad c\downarrow0.
 \label{eq:shortest}
\end{equation}
\end{lemma}
\begin{proof}
At an edge, $(\ell,p)=(1,1)$. Under series composition, shortest lengths add and their multiplicities multiply. Under parallel composition, the shortest length is the minimum child length and the multiplicities of children attaining that minimum add. Apply \eqref{eq:smallrules} with homogeneous leaf value $c$. In the CV case all leading coefficients remain one under products and maxima.
\end{proof}

The dependence on $\ell_H$ and $p_H$ is the rigorous form of the shortest-path aggregation used in~\cite{Percolation_LargeScale2022,NathGCP2026}; the present lemma applies to any fixed SP motif and to both the DV and CV rules.

\begin{theorem}[A topology-dependent critical width]\label{thm:widthDV}
Take $K$ independent copies of a fixed DV branch $H$ in parallel, with a single outer concentration operation. At elementary concurrence $c>0$, the least saturating width is
\begin{equation}
 K_c(H,c)=\left\lceil\frac{\ln2}{w(f_H(c))}\right\rceil.
 \label{eq:KcH}
\end{equation}
As $c\downarrow0$,
\begin{equation}K_c(H,c)\sim\frac{4\ln2}{p_H c^{2\ell_H}}.
 \label{eq:Kcweak}\end{equation}
Equivalently, the saturation threshold $c_{H,K}$ of the replicated branch satisfies
\begin{equation}
 c_{H,K}\sim\left(\frac{4\ln2}{p_H K}\right)^{1/(2\ell_H)},\qquad K\to\infty.
 \label{eq:cweak}
\end{equation}
\end{theorem}
\begin{proof}
Saturation is exactly $K w(f_H(c))\ge\ln2$, proving \eqref{eq:KcH}. By Lemma~\ref{lem:shortest}, $w(f_H(c))\sim p_H c^{2\ell_H}/4$. This proves \eqref{eq:Kcweak}, since rounding changes the width by less than one. The threshold $c_{H,K}\to0$: every fixed $c>0$ eventually saturates. Substituting it into
$K w(f_H(c_{H,K}))=\ln2$ proves \eqref{eq:cweak}.
\end{proof}
For a single-edge branch this gives $K_c\sim4\ln2/c^2$ and
$c_{*,K}\sim2\sqrt{\ln2/K}$. For a branch of shortest length $\ell_H>1$,
the width exponent becomes $2\ell_H$. The motif is held fixed in this
small-input limit; the estimate is not uniform over arbitrarily growing
motifs without further bounds.

\subsection{Hierarchically growing SP networks}\label{sec:hierarchy}
The previous DV \yaqi{critical regions} concern fixed modules repeated in series. To cover
a qualitatively different family with unbounded internal alternation, fix an
SP motif $H$ with $m\ge2$ leaves and replace each leaf by an independent copy
of the preceding generation. Starting with one edge of value $x_0$, the
outputs and resource counts are
\begin{equation}
 x_{n+1}=f_H(x_n),\qquad \mathcal M_n=m^n.\label{eq:iteration}
\end{equation}
This is an exact consequence of the protocol tree, not an approximation by a series chain. The elementary terminal distance is $\ell_H^n$. Recursions of this form are the exact renormalization recursions used for $(U,V)$-flowers in~\cite{Caesar2026}; here the iterated map is a deterministic entanglement response, and the quantity of interest is the convergence rate converted into a resource exponent rather than a survival probability.

\begin{theorem}[Fixed points and iteration scaling]\label{thm:iteration}
Let $f=f_H$ in either model. Every orbit of \eqref{eq:iteration} converges to a fixed point $x_*$. Set $\delta_n=|x_n-x_*|$, and exclude orbits that reach $x_*$ in finitely many steps when stating nonzero equivalents.
\begin{enumerate}[label=(\roman*),leftmargin=*]
\item If $f$ is locally $q$-Lipschitz near $x_*$ with $0<q<1$, then $\delta_n=O(q^n)$, or $O(\mathcal M_n^{\ln q/\ln m})$. If, more precisely, $\delta_{n+1}/\delta_n\to\lambda\in(0,1)$, then
\begin{equation}\delta_n=\mathcal M_n^{\ln\lambda/\ln m+o(1)}.
 \label{eq:hierlinear}\end{equation}
\item If along the attracting side $\delta_{n+1}=\delta_n-a\delta_n^{1+\sigma}+o(\delta_n^{1+\sigma})$
with $a,\sigma>0$, then
\begin{equation}
 \delta_n\sim(a\sigma n)^{-1/\sigma}
 =\left(\frac{a\sigma}{\ln m}\ln\mathcal M_n\right)^{-1/\sigma}.
 \label{eq:hierneutral}
\end{equation}
\item If $\delta_{n+1}=A\delta_n^k(1+o(1))$ with $A>0$ and $k>1$, then there is $\kappa>0$, depending on the orbit, such that
\begin{equation}
 -\ln\delta_n\sim\kappa k^n
 =\kappa\mathcal M_n^{\ln k/\ln m}.
 \label{eq:hiersuper}
\end{equation}
\end{enumerate}
\end{theorem}
\begin{proof}
The map $f$ is continuous and nondecreasing. If $x_1\ge x_0$, monotonicity gives $x_{n+1}\ge x_n$ for every $n$; otherwise the orbit is nonincreasing. It is bounded, hence converges, and continuity gives $f(x_*)=x_*$. The contraction bound follows after the orbit enters the stated neighborhood.
For the ratio assertion, average $\ln(\delta_{j+1}/\delta_j)\to\ln\lambda$.

In (ii), the Taylor expansion of $(1-t)^{-\sigma}$ gives $\delta_{n+1}^{-\sigma}-\delta_n^{-\sigma}=a\sigma+o(1)$. Summation proves the equivalent. In (iii), let $y_n=-\ln\delta_n$.
Then $y_{n+1}=k y_n-\ln A+o(1)$, so $k^{-n}y_n$ converges by the convergence of the associated geometric series of bounded increments. Its limit is positive: once $y_n$ is sufficiently large, the bounded
additive term cannot reduce the limiting rescaled value to zero. Thus $y_n\sim\kappa k^n$. Substitute $n=\ln\mathcal M_n/\ln m$ throughout.
\end{proof}

\begin{corollary}[Topology determines two hierarchical boundary exponents]
\label{cor:hierboundary}
For $0<x_0<1$ and any fixed motif with $\ell_H\ge2$, an orbit tending to zero in either
model satisfies
\begin{equation}
 -\ln x_n\sim\kappa_0\mathcal M_n^{\ln\ell_H/\ln m},\quad\kappa_0>0.
 \label{eq:hierzero}
\end{equation}
Such orbits exist for all sufficiently small positive initial values.
For CV, let $\tau_H$ be the minimum number of edges whose removal disconnects
the terminals. If $\tau_H\ge2$, all initial values sufficiently close to one
converge to one, and these orbits satisfy
\begin{equation}
 -\ln(1-x_n)\sim\kappa_1\mathcal M_n^{\ln\tau_H/\ln m},\quad\kappa_1>0.
 \label{eq:hierone}
\end{equation}
For DV motifs without terminal bridges, an orbit converging to one reaches
one after finitely many iterations.
\end{corollary}
\begin{proof}
Lemma~\ref{lem:shortest} gives $f(x)\sim A x^{\ell_H}$ with $A>0$.
If $\ell_H\ge2$, then $f(x)<x$ near zero; a sufficiently small interval
contains no positive fixed point, and its orbits tend to zero.
Theorem~\ref{thm:iteration}(iii) proves \eqref{eq:hierzero}.

The edge connectivity of a two-terminal SP motif obeys
$\tau_{\text{edge}}=1$, $\tau_S=\min_i\tau_i$, and
$\tau_P=\sum_i\tau_i$. These rules follow because a series network is
disconnected by cutting one child, whereas a parallel network requires cutting
every child. Applying \eqref{eq:nearonerules} shows
$1-f_{H,{\rm CV}}(1-\delta)\sim A_H^{{\rm CV}}\delta^{\tau_H}$ with
$A_H^{{\rm CV}}>0$. If $\tau_H\ge2$, this is an attracting neighborhood of one;
apply Theorem~\ref{thm:iteration}(iii) to the deficit. Finally a bridge-free
DV motif has $f_H(x)=1$ for $x\ge c_H<1$, so any orbit tending to one
eventually crosses that threshold and then reaches one.
\end{proof}

\begin{example}[Diamond hierarchy]
For $H=P(S(e_1,e_2),S(e_3,e_4))$, $m=4$, $\ell_H=2$, and $\tau_H=2$.
The DV recursion is $x_{n+1}=g_2(x_n^2)$. Its extinguishing orbits obey
$-\ln x_n\sim\kappa\sqrt{\mathcal M_n}$, while orbits converging to one
eventually saturate exactly. The CV recursion is
\begin{equation}
 x_{n+1}=\left[1+\frac{(1-x_n^4)^2}{x_n^4}\right]^{-1/2}.
\end{equation}
It satisfies $f(x)\sim x^2$ at zero and
$1-f(1-\delta)\sim8\delta^2$ at one. Hence both attracting boundary
regimes have stretched-exponential behavior in $\sqrt{\mathcal M_n}$.
There is at least one interior fixed point: $f(x)-x<0$ near zero and
$f(x)-x>0$ near one. No uniqueness or interior critical exponent is inferred
from that sign argument.
\end{example}

\begin{proposition}[Composition with residual errors]\label{prop:operator}
Let $(X,\|\cdot\|)$ be a common normed state space, $z_n=T_n(z_{n-1})$, and
$z_*$ a reference state. Suppose
\begin{equation}
 \|T_n(u)-T_n(v)\|\le q_n\|u-v\|,\qquad
 \|T_n(z_*)-z_*\|\le b_n.
\end{equation}
With $Q_{j,n}=\prod_{k=j+1}^n q_k$ and $Q_{n,n}=1$,
\begin{equation}
 \|z_n-z_*\|\le Q_{0,n}\|z_0-z_*\|+\sum_{j=1}^n b_j Q_{j,n}.
 \label{eq:opbound}
\end{equation}
If a scalar output $\Phi$ is locally H\"older with exponent $\theta>0$ and constant $L$, its error is at most $L$ times the right-hand side raised to $\theta$, once the states are in that neighborhood.
\end{proposition}
\begin{proof}
The triangle inequality gives
$\|z_n-z_*\|\le q_n\|z_{n-1}-z_*\|+b_n$. Iteration proves
\eqref{eq:opbound}; apply the H\"older inequality for $\Phi$.
\end{proof}
This is the chain version of the influence bound \eqref{eq:influence}. An SP decomposition does not by itself provide a common state space, a common fixed point, or constants bounded strictly below one.
Those hypotheses must be checked before importing a contraction exponent. With $b_n=0$ and $q_n\le q<1$, the output error is $O(q^{\theta n})$; with nonzero residuals their weighted sum must also be controlled.

\begin{proposition}[Resource conversion]\label{prop:resources}
The elementary resource count of a finite SP tree is the sum of the resource
counts of its children at either an $S$ or a $P$ vertex. In particular:
\begin{enumerate}[label=(\roman*),leftmargin=*]
\item Serial repetitions of a fixed motif with $m_H$ resources have
$\mathcal M_N=m_HN$. The \yaqi{critical regions} in Corollary~\ref{cor:DVwindows} retain
their exponents in $\mathcal M_N$.
\item The CV schedules of Corollary~\ref{cor:CVschedules} use
\begin{equation}
 \mathcal M_N=m_H\sum_{n=1}^N K_n
 =\begin{cases}
 m_H N(N+1)/2,&K_n=n,\\
 m_H\gamma N\ln N+O(N),&K_n=\lceil\gamma\ln(n+1)\rceil.
 \end{cases}\label{eq:CVresources}
\end{equation}
For the linear schedule, the exact relation $N=(\sqrt{1+8\mathcal M_N/m_H}-1)/2$ converts \eqref{eq:CVlinear} to
\begin{equation}
 \ln\Delta_N=-b\sqrt{2\mathcal M_N/m_H}+O(1),\qquad b=-\ln r.
\end{equation}
For the logarithmic schedule above threshold,
\begin{equation}
 \Delta_N\asymp\left(\frac{\mathcal M_N}{\ln\mathcal M_N}\right)^{1-\beta}.
\end{equation}
Below threshold, $-\ln E_N\asymp (\mathcal M_N/\ln\mathcal M_N)^{1-\beta}$; at threshold,
$-\ln E_N\asymp\ln\mathcal M_N$.
\item Under motif substitution, $\mathcal M_n=m^n$, giving
\eqref{eq:hierlinear}--\eqref{eq:hiersuper}. An exponential rate in
generation number can therefore be algebraic in total resources.
\end{enumerate}
\end{proposition}
\begin{proof}
Subnetwork edge sets are disjoint, so the counts add. For logarithmic widths,
$\sum_{n=1}^N\ln(n+1)=N\ln N+O(N)$, and ceiling errors total $O(N)$.
It follows that $N\sim\mathcal M_N/(m_H\gamma\ln\mathcal M_N)$.
Substitution into the established rates proves the conversions. Hierarchical
counts multiply by $m$ at every generation.
\end{proof}

\section{Conclusions and precise limitations}

For product-rule networks, logarithmic losses separate two mechanisms that should not be conflated. When the accumulated loss diverges, the final entanglement decays to zero at the rate $\exp(-S_N)$.
When the accumulated loss is finite, the limiting entanglement is positive and the finite-size discrepancy is asymptotic to the remaining tail loss multiplied by the limiting value. This distinction
is necessary when transferring a contraction-based scaling argument from an operator iteration to an entanglement network.

The local condition $1-e_n\sim an^{-p}$ exhibits a precise boundary at $p=1$. Below this boundary, the cumulative defect produces stretched-exponential attenuation. At the boundary, the decay is algebraic up to possible slowly varying corrections. Above the boundary, the same power law describes a summable local defect and therefore a positive global limit, with a convergence exponent $p-1$.
One-sided local bounds give useful finite-size guarantees even when a matching asymptotic equivalent is unavailable.

The concentration examples show how an architecture determines the effective loss sequence. Under the specified CV rule, a linear width schedule produces a geometric tail, whereas a logarithmic width
schedule produces a power-law tail. The latter reduces the resource count from order $N^2$ to order $N\ln N$, at the cost of slower convergence. Under the specified DV rule, finite-width saturation
creates a different phenomenon: for fixed $K\ge2$, the attenuation rate vanishes quadratically at the threshold, which yields the explicit scaling function in Theorem~\ref{thm:dv-scaling}.

The scope of these conclusions is deliberately limited to networks and protocols satisfying the stated scalar rules. Extending the analysis to approximate product laws, order-dependent reductions,
nonidentical concentration protocols, or stochastic link resources requires additional assumptions controlling the resulting errors. Likewise, a scaling law in the effective length $N$ should be
converted using the actual resource count before comparing architectures with different width schedules.

Every finite SP reduction protocol is covered by the recursive calculus and its error bounds. The accumulated-loss theorem extends without changing its proof to serial sequences of arbitrary SP modules; the loss must be computed after internal reduction. Fixed outer compositions propagate limits through
their gates, with sums of exponents at series gates, selection of the smallest decay exponent at parallel gates, and distinct saturation rules in the DV and CV models. For CV concentration, the ratio $U_n=D_n/M_n$ replaces a bare width count and gives an exact summability criterion. For a fixed homogeneous
DV motif, terminal bridges determine whether the repeated-module \yaqi{critical region} has exponent one or one half. Weak-input widths depend on shortest-path length and multiplicity, while hierarchical CV saturation depends on minimum cut cardinality.

These are statements about explicitly defined protocol families. They do not assert a universal scaling law for an unspecified growing SP network, uniform constants over all motifs, or global LOCC optimality. Heterogeneous edge parameters can be handled by the general recursion, interval bounds, and local expansions, but the homogeneous bridge classification should not be applied to an arbitrary parameterization without checking its order of contact with the saturation set. Arbitrarily varying topology requires control of the resulting root losses or influence weights. These qualifications are
necessary mathematical hypotheses, rather than gaps filled by extrapolating a fitted exponent.

\section*{Acknowledgment}
Kan He was supported by National Natural Science Foundation of China (Grant Nos. 12271394). Jinchuan Hou was supported by National Natural Science Foundation of China (Grant Nos. 12171290). Jun Shu was supported by National Key Research and Development Program of China (Grant No. 2025YFA1018600), in part by National Natural Science Foundation of China (Grant Nos. 62476214).

\end{document}